\documentclass[10pt,a4paper]{article}
\usepackage[T1]{fontenc}
\usepackage[top=24mm,bottom=24mm,left=25mm,right=25mm,headheight=20pt,headsep=6mm,footskip=12mm]{geometry}
\usepackage{amsmath,amssymb,amsthm,mathtools}
\usepackage[sc]{mathpazo}
\usepackage[scaled=.91]{helvet}
\usepackage{courier}
\usepackage{booktabs,array,tabularx,graphicx,xcolor,fancyhdr,enumitem}
\usepackage{caption}
\usepackage{hyperref}
\definecolor{ink}{HTML}{142E43}
\definecolor{teal}{HTML}{006862}
\definecolor{slate}{HTML}{435E71}
\definecolor{rulegray}{HTML}{B7C8D1}
\definecolor{rust}{HTML}{A14A22}
\newcommand{\paperauthor}{Wenrui Liu, Fei Chen}
\newcommand{\byline}{%
  \begingroup\raggedright\setlength{\parskip}{0pt}%
  \noindent{\large\bfseries\color{ink}Wenrui Liu\qquad Fei Chen\textsuperscript{*}}\par
  \vspace{3pt}%
  \noindent{\small\color{slate}Department of Mechanical and Automation Engineering, The Chinese University of Hong Kong}\par
  \vspace{2pt}%
  \noindent{\small
    W. Liu\enspace\href{mailto:wrliu@mae.cuhk.edu.hk}{\texttt{wrliu@mae.cuhk.edu.hk}}%
    \qquad\textsuperscript{*}Corresponding author\enspace
    \href{mailto:feichen@cuhk.edu.hk}{\texttt{feichen@cuhk.edu.hk}}}\par
  \endgroup}
\newcommand{\papertitle}{Causal Discovery from Batched Marginal Tables}
\newcommand{\papersubtitle}{Information loss, sharp thresholds and finite-sample recovery}
\author{Wenrui Liu \and Fei Chen}
\title{Causal Discovery from Batched Marginal Tables: Information loss, sharp thresholds and finite-sample recovery}
\renewcommand{\maketitle}{%
  \noindent{\small\sffamily\bfseries\color{teal}WORKING PAPER}\hfill
  {\small\sffamily\color{slate}December 2026}
  \par\vspace{2pt}\noindent{\color{teal}\rule{\linewidth}{1.05pt}}
  \par\vspace{9pt}
  {\raggedright\noindent\fontsize{19.8}{23.6}\selectfont\bfseries\color{ink}\papertitle\par}
  \vspace{5pt}
  {\raggedright\noindent\fontsize{12.2}{15.3}\selectfont\color{slate}
  \papersubtitle\par}
  \vspace{6pt}
  \byline
  \vspace{6pt}}
\renewenvironment{abstract}
  {\noindent{\sffamily\bfseries\color{teal}Abstract}\par\noindent\ignorespaces}
  {\par}
\hypersetup{colorlinks=true,linkcolor=teal,urlcolor=teal,citecolor=teal,
  pdfauthor={\paperauthor},pdftitle={\papertitle: \papersubtitle},
  pdfsubject={\papersubtitle},
  pdfkeywords={Markov equivalence, aggregate observations, Hellinger distance, cumulants},
  bookmarksopen=true,bookmarksopenlevel=1,pdfdisplaydoctitle=true}
\renewcommand{\headrule}{\hbox to\headwidth{\color{rulegray}\leaders\hrule height .45pt\hfill}}
\fancypagestyle{first}{\fancyhf{}\renewcommand{\headrule}{}\fancyfoot[R]{\normalsize\sffamily\bfseries\thepage}}
\setlist{itemsep=1.5pt,topsep=3pt,parsep=1pt,leftmargin=1.65em}
\numberwithin{equation}{section}
\newtheorem{theorem}{Theorem}
\newtheorem{lemma}[theorem]{Lemma}
\newtheorem{proposition}[theorem]{Proposition}
\newtheorem{corollary}[theorem]{Corollary}
\theoremstyle{definition}\newtheorem{definition}{Definition}
\newcommand{\key}[1]{\par\smallskip\noindent\textbf{#1}\enspace}
\newcommand{\Pa}{\operatorname{pa}}
\newcommand{\KL}{D_{\mathrm{KL}}}
\newcommand{\Cov}{\operatorname{Cov}}
\newcommand{\Var}{\operatorname{Var}}
\newcommand{\indep}{\mathbin{\perp\!\!\!\perp}}
\newcommand{\EX}{\mathbb E}
\newcommand{\RR}{\mathbb R}
\newcommand{\ZZ}{\mathbb Z}
\newcommand{\TV}{\operatorname{TV}}
\newcommand{\id}{\mathbf{1}}

\newcommand{\cC}{\mathcal C}
\newcommand{\cD}{\mathcal D}
\newcommand{\cF}{\mathcal F}
\newcommand{\cG}{\mathcal G}

\newcommand{\cK}{\mathcal K}

\newcommand{\cP}{\mathcal P}
\newcommand{\cS}{\mathcal S}

\newcommand{\cX}{\mathcal X}

\newcommand{\bD}{D_{\mathrm B}}
\newcommand{\prob}{\mathbb P}
\newcommand{\wh}{\widehat}
\newcommand{\Rstar}{r_{\!*}}
\newcommand{\infobox}[1]{\par\smallskip\noindent\begin{minipage}{\linewidth}
  {\color{teal}\hrule height .8pt}\vspace{5pt}
  #1\par\vspace{5pt}{\color{rulegray}\hrule height .55pt}
  \end{minipage}\par\smallskip}
\newcolumntype{Y}{>{\raggedright\arraybackslash}X}
\newcolumntype{L}[1]{>{\raggedright\arraybackslash}p{#1}}
\newcommand{\tabstyle}{\small\renewcommand{\arraystretch}{1.16}\setlength{\tabcolsep}{4.2pt}}
\newcommand{\RowsThree}{%
16 & Joint & P & 99.8 & 99.8 & 69.3 & 99.8 & 99.8 & 99.8 & [98.9, 100.0]\\
16 & Joint & T & 100.0 & 100.0 & 100.0 & 100.0 & 100.0 & 100.0 & [99.3, 100.0]\\
16 & Pairs & P & 100.0 & 100.0 & 76.2 & 100.0 & 87.9 & 97.9 & [96.2, 98.8]\\
16 & Pairs & T & 53.3 & 53.5 & 98.8 & 53.5 & 95.9 & 99.6 & [98.6, 99.9]\\
16 & Singles & P & 0.0 & 0.0 & 49.4 & 87.7 & 61.9 & 61.9 & [57.6, 66.0]\\
16 & Singles & T & 0.0 & 0.0 & 47.7 & 2.5 & 47.1 & 47.1 & [42.8, 51.4]\\
64 & Joint & P & 99.8 & 99.8 & 67.0 & 99.8 & 100.0 & 100.0 & [99.3, 100.0]\\
64 & Joint & T & 100.0 & 100.0 & 100.0 & 100.0 & 100.0 & 100.0 & [99.3, 100.0]\\
64 & Pairs & P & 0.2 & 0.2 & 75.4 & 98.8 & 85.0 & 96.7 & [94.7, 97.9]\\
64 & Pairs & T & 0.0 & 0.4 & 69.5 & 18.6 & 57.0 & 62.7 & [58.4, 66.8]\\
64 & Singles & P & 0.0 & 0.0 & 1.2 & 0.0 & 24.6 & 24.6 & [21.1, 28.5]\\
64 & Singles & T & 0.0 & 0.0 & 0.0 & 0.0 & 0.2 & 0.2 & [0.0, 1.1]\\
}

\newcommand{\RowsFour}{%
8 & Triples & 0.0 & 45.3 & 45.3 & 75.9 & 74.5 & 74.5 & [20.8, 37.5]\\
8 & Pairs & 1.9 & 12.8 & 12.8 & 43.5 & 49.9 & 58.3 & [37.0, 54.1]\\
8 & Singles & 17.5 & 1.2 & 1.5 & 8.4 & 22.7 & 22.7 & [15.5, 27.4]\\
32 & Triples & 0.0 & 45.7 & 45.7 & 75.0 & 74.0 & 74.0 & [20.1, 36.3]\\
32 & Pairs & 9.0 & 1.9 & 2.1 & 18.6 & 30.7 & 41.0 & [30.6, 47.8]\\
32 & Singles & 81.4 & 0.0 & 0.0 & 0.0 & 1.1 & 1.1 & [0.2, 2.1]\\
1+15 & Triples & 0.0 & 45.1 & 45.1 & 75.2 & 73.6 & 73.6 & [20.5, 36.6]\\
1+15 & Pairs & 1.4 & 13.1 & 13.4 & 42.1 & 48.4 & 55.4 & [33.8, 50.8]\\
1+15 & Singles & 2.9 & 6.1 & 6.2 & 33.2 & 37.3 & 37.3 & [24.7, 37.6]\\
}

\newcommand{\RowsMixed}{%
96 & Joint & 576.0 & 0.0 & \(28.62\pm0.82\) & \(28.62\pm0.82\) & 8/64\\
96 & Rotating & 96.0 & 100.0 & \(122.71\pm3.65\) & \(103.02\pm3.39\) & 19/64\\
96 & Singles & 28.8 & 100.0 & \(288.31\pm12.34\) & \(193.81\pm6.84\) & 0/64\\
384 & Joint & 2,304.0 & 0.0 & \(7.12\pm0.18\) & \(7.12\pm0.18\) & 64/64\\
384 & Rotating & 384.0 & 96.9 & \(32.70\pm0.88\) & \(31.11\pm0.86\) & 49/64\\
384 & Singles & 115.2 & 100.0 & \(82.38\pm2.23\) & \(71.92\pm2.06\) & 38/64\\
1,536 & Joint & 9,216.0 & 0.0 & \(1.84\pm0.05\) & \(1.84\pm0.05\) & 64/64\\
1,536 & Rotating & 1,536.0 & 28.1 & \(7.68\pm0.19\) & \(7.66\pm0.19\) & 48/64\\
1,536 & Singles & 460.8 & 89.1 & \(18.93\pm0.54\) & \(18.12\pm0.50\) & 62/64\\
}

\newcommand{\RowsWide}{%
8 & -- & Direct & 0.00 & \(8.92\pm0.24\) & \(0.00\pm0.00\) & \(0.71\pm0.16\) & 12/24\\
8 & 8 & Design & 0.00 & \(8.79\pm0.25\) & \(0.50\pm0.16\) & \(0.83\pm0.18\) & 4/24\\
8 & 8 & Variance & 0.00 & \(8.58\pm0.28\) & \(0.08\pm0.06\) & \(1.04\pm0.20\) & 8/24\\
8 & 32 & Design & 0.50 & \(7.83\pm0.25\) & \(0.79\pm0.20\) & \(1.79\pm0.20\) & 2/24\\
8 & 32 & Variance & 0.50 & \(7.62\pm0.28\) & \(0.04\pm0.04\) & \(2.00\pm0.24\) & 2/24\\
20 & -- & Direct & 0.00 & \(24.21\pm0.61\) & \(0.38\pm0.16\) & \(1.88\pm0.30\) & 2/24\\
20 & 8 & Design & 0.29 & \(23.62\pm0.61\) & \(3.46\pm0.36\) & \(2.46\pm0.29\) & 0/24\\
20 & 8 & Variance & 0.29 & \(23.12\pm0.62\) & \(0.75\pm0.18\) & \(2.96\pm0.36\) & 0/24\\
20 & 32 & Design & 3.00 & \(22.17\pm0.58\) & \(7.12\pm0.63\) & \(3.92\pm0.35\) & 0/24\\
20 & 32 & Variance & 3.00 & \(21.54\pm0.62\) & \(2.33\pm0.37\) & \(4.54\pm0.36\) & 0/24\\
}

\newcommand{\RowsScale}{%
5 & 1 & 15 & 25 & DP & 0.20 & 0.17 & 8 & 8 & 16\\
5 & 2 & 25 & 55 & DP & 0.23 & 0.16 & 7 & 14 & 16\\
5 & 3 & 30 & 75 & DP & 0.41 & 0.17 & 9 & 12 & 16\\
5 & 4 & 31 & 80 & DP & 0.43 & 0.17 & 8 & 11 & 16\\
8 & 1 & 36 & 64 & DP & 0.30 & 2.49 & 8 & 8 & 16\\
8 & 2 & 92 & 232 & DP & 0.31 & 1.84 & 4 & 6 & 16\\
8 & 3 & 162 & 512 & DP & 1.09 & 3.37 & 6 & 10 & 15\\
8 & 4 & 218 & 792 & DP & 1.30 & 2.56 & 6 & 9 & 15\\
10 & 1 & 55 & 100 & DP & 0.36 & 13.98 & 8 & 8 & 16\\
10 & 2 & 175 & 460 & DP & 0.82 & 14.77 & 1 & 3 & 11\\
10 & 3 & 385 & 1,300 & DP & 1.04 & 7.82 & 4 & 8 & 12\\
10 & 4 & 637 & 2,560 & DP & 1.57 & 6.99 & 5 & 7 & 11\\
20 & 1 & 210 & 400 & beam & 0.56 & 7.94 & 1 & 2 & --\\
20 & 2 & 1,350 & 3,820 & beam & 3.97 & 18.45 & 1 & 2 & --\\
20 & 3 & 6,195 & 23,200 & beam & 22.16 & 66.25 & 1 & 3 & --\\
20 & 4 & 21,699 & 100,720 & beam & 97.03 & 225.55 & 0 & 1 & --\\
}

\newcommand{\RowsExact}{%
32 & 0 & \(31.84\pm2.01\) & \(32.81\pm2.12\) & \(33.37\pm2.03\)\\
32 & 0.6 & \(34.70\pm1.96\) & \(34.94\pm2.08\) & \(9.17\pm0.73\)\\
256 & 0 & \(4.18\pm0.26\) & \(4.18\pm0.26\) & \(4.17\pm0.26\)\\
256 & 0.6 & \(5.07\pm0.32\) & \(5.05\pm0.32\) & \(1.16\pm0.07\)\\
}
\begin{document}
\thispagestyle{first}
\begingroup
\linespread{1.075}\selectfont
\maketitle
\begin{abstract}
Each batch of independent observations is released as several marginal tables. They share the same rows, but the row identifiers are lost. We prove a uniform two-sided comparison between the Bhattacharyya distance of two such releases and a weighted sum of squared marginal differences. In a batch of size \(m\), a marginal requiring \(r\) tables to cover its variables receives weight \(m^{2-r}\). The comparison holds for arbitrary overlaps on fixed finite alphabets with row masses bounded below. It yields cellwise minimax rates and a sharp recovery threshold for faithful, causally sufficient directed acyclic graphs of maximum indegree \(k\). A single estimator recovers the Markov equivalence class at every fixed law exactly when the accumulated weight diverges for every set of \(k+1\) variables. We give a finite-sample guarantee in terms of a graph score gap, a streaming estimator and a penalized search. Averaging redundant covers substantially improves two-table reconstructions in some experiments. With only singleton tables, exact recovery can remain rare even after all negative probabilities have been removed.
\end{abstract}
\par\medskip\noindent{\color{rulegray}\rule{\linewidth}{.5pt}}

\section{Introduction}\label{sec:intro}

Public statistics often allow several views of the same records. The Office for National Statistics, for example, provides multivariate tables and a custom dataset service for Census 2021 in England and Wales~\cite{ons}. Disclosure controls there include perturbation~\cite{onsprivacy}. We study an ideal experiment with exact counts in order to isolate what is lost by removing correspondence alone.

Suppose a registry retains the tables for \(A,B\) and for \(B,C\) each month. With no row identifiers, the registry cannot link a particular observation of \(A\) to one of \(C\). Still, an unusually large count in one table may coincide with an unusually large count in the other. The cofluctuation carries information about a joint probability that neither table reports. Pooling all months before publication removes the opportunity to measure that cofluctuation repeatedly.

This distinction matters even with three binary variables. The same three bivariate population tables can describe a faithful path or a faithful triangle. A comparison of population tables therefore leaves an important question open. Could an estimator exploit dependence among the sampling errors in a single release, with arbitrarily many rows? And if a single release is insufficient, how many batches suffice as the number of rows per batch grows?

We answer both questions by relating a set cover problem on the reported tables to the statistical distance between the resulting count distributions. The answer depends on how many tables must be combined to see an interaction. For three singleton tables and a three-way interaction, a batch of size \(m\) can convey information of order \(1/m\). The same batch conveys order-one information for a two-table interaction and order-\(m\) information for a difference visible in a single table. Theorem~\ref{th:distance} quantifies this distinction for arbitrary row distributions under positivity, before any graphical assumptions enter. The finite-sample result in Section~\ref{sec:finite} then isolates the additional difficulty of selecting a graph.

\par\endgroup
\clearpage
\subsection{A path and a triangle with identical pair tables}\label{sec:example}

Let \(A,B,C\in\{-1,+1\}\) and put
\begin{equation}\label{eq:path}
 P_\tau(a,b,c)=\tfrac18\left(1+\tfrac12 ab+\tfrac12 bc+\tfrac14 ac+\tau abc\right),
 \qquad \tau\in\{0,1/8\}.
\end{equation}
The smallest cell has mass \(1/64\) across the two laws. The term in \(abc\) disappears on summing out any coordinate. Each pair remains dependent. Direct conditioning gives
\[
 \Cov(A,C\mid B=b)=\tau b,\quad
 \Cov(A,B\mid C=c)=3/8+\tau c,\quad
 \Cov(B,C\mid A=a)=3/8+\tau a.
\]
For binary variables zero covariance is equivalent to independence. Thus \(P_0\) is faithful to the path \(A\to B\to C\) and \(P_{1/8}\) to a complete acyclic orientation. The third-order moment \(\EX[ABC]=\tau\) distinguishes their skeletons.

\begin{figure}[htbp]
\centering\includegraphics[width=\linewidth]{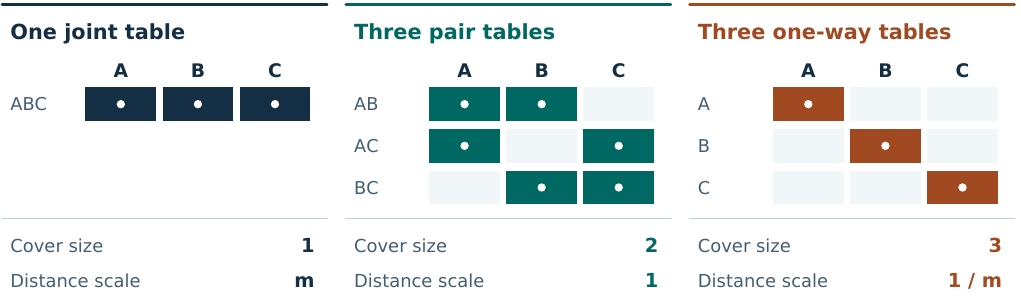}
\caption{Three releases for the same three coordinates. Each row of boxes represents one available table. The first design reports the joint interaction, the second makes it accessible through covariances, and the third requires a third-order statistic across batches. The scaling compares the two laws in~\eqref{eq:path}.}
\label{fig:access}
\end{figure}

Consider a batch of \(m\) independent rows. The table for \(A,B\) and a table containing \(C\) give the two sums
\[
 U=\sum_{i=1}^{m}(A_iB_i-1/2),\qquad V=\sum_{i=1}^{m}C_i.
\]
The shared row index survives in the expectation of the product. Independence kills the off-diagonal terms, giving
\begin{equation}\label{eq:uv}
 \EX[UV/m]=\tau,\qquad
 \Var(UV/m)=\tfrac34+(1-2/m)\tau^2 .
\end{equation}
Indeed, for \(X=AB-1/2\), the nonzero contributions to \(\EX[U^2V^2]\) come from one row repeated four times or two rows used twice. They sum to \(3m/4+m(m-1)(3/4+2\tau^2)\).
Averaging \(UV/m\) over independent batches is consistent whenever their number diverges. The nonvanishing variance for one batch says little about other estimators. Our lower bound will apply to \emph{every} estimator, even one given all three empirical pair tables and both candidate laws.

\key{Scope of the question.}
The table layout is chosen before observing data. If a separate count increment is published after each row, the single-coordinate increments reconstruct that row. If tables come from disjoint samples, the cross-table covariance argument no longer applies. Our experiment retains the batch labels and releases each batch once.
\clearpage
\section{Observation model and recovery threshold}\label{sec:model}

Let \(O=[d]\), \(1\le k<d\), and \(\cX=\prod_{i\in O}\cX_i\), with \(2\le |\cX_i|<\infty\). Dimensions and alphabets are fixed. We start with a common layout and allow varying layouts in Section~\ref{sec:changing}. A row is \(X\sim P\) on \(\cX\). We write \(P_U\) for its marginal on \(U\). Our causal model class \(\cP_k\) consists of all strictly positive laws faithful to a causally sufficient directed acyclic graph (DAG) on \(O\) of maximum indegree at most \(k\). Faithfulness means that the conditional independences coincide with the graph's d-separations. All parent sets satisfying the bound are allowed.

Two DAGs are Markov equivalent precisely when they have the same skeleton and unshielded colliders~\cite{chickering02}. Write \(\cC(P)\) for the entire equivalence class under faithfulness. An unshielded collider is \(i\to j\leftarrow l\) with \(i,l\) nonadjacent. The skeleton \(K(P)\) drops arrowheads. The skeleton is a strictly weaker recovery target in general.

\subsection{Data available to the estimator}

At stage \(n\), a deterministic design specifies \(J=J_n\) independent batches of known positive integer sizes \(m_b=m_{nb}\), \(1\le b\le J\). All rows in all batches are independent with the same law \(P\). The estimator receives the design and, for each \(S\) in a fixed collection \(\cS\) of nonempty subsets of \(O\), all counts
\begin{equation}\label{eq:counts}
 C_{b,S}(x_S)=\sum_{i=1}^{m_b}\id\{X_{bi,S}=x_S\},\qquad x_S\in\cX_S.
\end{equation}
Batches are distinguishable. Within a batch each table uses all the same rows. Only the stage-\(n\) counts are available at that stage. A randomized estimator may use an independent seed. No computational limit is imposed in the statistical theorem. The stages need not be nested.

\begin{definition}[Coverage and information scale]\label{def:cover}
For nonempty \(U\subseteq O\), let
\[
 r(U)=\min\left\{j: U\subseteq S_1\cup\cdots\cup S_j,\ S_i\in\cS\right\},
 \qquad
 \Rstar=\max_{|U|=k+1}r(U).
\]
An empty minimum is infinity. For finite \(j\ge1\) set
\begin{equation}\label{eq:T}
 T_j=T_{j,n}=\sum_{b=1}^{J}m_b^{2-j},\qquad T_\infty=0 .
\end{equation}
In particular \(T_1\) is the sample size, \(T_2\) is the batch count, and \(T_3\) is the sum of inverse batch sizes.
\end{definition}

\begin{theorem}[Sharp recovery condition]\label{th:main}
The following are equivalent for any sequence of designs as above.
\begin{enumerate}[label=(\roman*)]
\item \(T_{\Rstar,n}\to\infty\).
\item There is a sequence of estimators with \(\Pr_P\{\wh{\cC}_n=\cC(P)\}\to1\) for every \(P\in\cP_k\).
\item There is a sequence of estimators with \(\Pr_P\{\wh K_n=K(P)\}\to1\) for every \(P\in\cP_k\).
\end{enumerate}
If (i) fails, there are two fixed members of \(\cP_k\) with different skeletons and a subsequence along which the maximum of the two error probabilities is bounded below by a positive constant for every skeleton estimator.
\end{theorem}

\noindent
One estimator must work at each fixed \(P\). A specific distribution can be easier. Failure of the threshold rules out success throughout the class, and success above it allows the sample size to depend on \(P\). We assume no minimum signal. The proof gives an estimator in Section~\ref{sec:recovery}, a distance bound in Sections~\ref{sec:testing}--\ref{sec:smoothing}, and a faithful pair attaining the bound in Section~\ref{sec:converse}.

\clearpage
\subsection{Consequences for the release design}\label{sec:design}

\begin{corollary}[Equal batches and a single release]\label{cor:single}
If \(\bigcup\cS=O\) and all batches have size \(m\), the sharp condition is
\[
                         Jm^{\,2-\Rstar}\longrightarrow\infty .
\]
For \(J=1\) and \(m\to\infty\), recovery is possible exactly when each \((k+1)\)-set is contained in at least one reported scope. If all \(s\)-variable tables are reported, then \(\Rstar=\lceil(k+1)/s\rceil\).
\end{corollary}
\begin{proof}
Substitute the common batch size into~\eqref{eq:T}. In the last assertion \(j\) scopes can cover at most \(js\) coordinates, and a partition into pieces of size at most \(s\) attains the bound by extending each piece to an \(s\)-set.
\end{proof}

\begin{table}[htbp]
\caption{Representative designs. The target has \(k=2\) and \(d=3\) except in the last row, which has \(k=3\) and \(d=4\). Juxtaposition denotes a table scope.}
\centering\tabstyle
\begin{tabular*}{\linewidth}{@{\extracolsep{\fill}}lcll@{}}
\toprule
Tables & \(\Rstar\) & Scale for arbitrary sizes & Condition for equal sizes\\
\midrule
\(ABC\)          &1& \(\sum_b m_b\) & \(Jm\to\infty\)\\
\(AB,BC,AC\)     &2& \(J\) & \(J\to\infty\)\\
\(AB,C\)         &2& \(J\) & \(J\to\infty\)\\
\(A,B,C\)        &3& \(\sum_b 1/m_b\) & \(J/m\to\infty\)\\
\(A,B,C,D\)      &4& \(\sum_b 1/m_b^2\) & \(J/m^2\to\infty\)\\
\bottomrule
\end{tabular*}
\end{table}

\key{Unequal batches.}
With \(J\) and the total row count fixed, convexity shows that balanced batches minimize \(T_j\) for \(j>2\), up to integer rounding. At mean size eight, alternating sizes one and fifteen give \(T_3/J=8/15\), compared with \(1/8\) for equal batches. The ratio is \(64/15\). For \(j=2\) the two values of \(T_j\) coincide. Comparisons of the scales concern rates for fixed distributions. They do not rank finite-sample error for every estimator.

\key{The role of the model class.}
The maximum in Definition~\ref{def:cover} is over \emph{all} \((k+1)\)-sets. This matters when assigning a scientific meaning to a table layout. If a separate constraint rules out every edge in a particular region, missing a table there may be harmless. Our converse uses the freedom to place a hard subgraph on any uncovered target. Appendix~\ref{sec:latent} treats a different target, the set of compatible structures.

\key{Numerical tables versus conditional independence statements.}
Having all \((k+1)\)-variable numerical tables can be strictly more informative than knowing every elementary conditional independence they allow one to test. On \(k+2\) vertices take a complete graph minus one pair \(A,C\). Order the other \(k\) vertices into a complete DAG and point each toward both \(A\) and \(C\). Choose faithful parameters, as justified in Lemma~\ref{lem:witness}. All adjacencies stay dependent under every conditioning set. The only missing adjacency is separated just by conditioning on all \(k\) common parents. Changing the missing pair changes the skeleton, yet all assertions \(X_i\indep X_j\mid X_W\) with \(|W|\le k-1\) have the same answer in both graphs. A direct test with \(|W|=k\) uses \(k+2\) coordinates. The score used below only needs \(k+1\).
\clearpage
\section{Recovery from the released counts}\label{sec:recovery}

\subsection{Estimating a joint moment from several tables}

Let \(F_1,\ldots,F_s\) be bounded functions of a single row, each computable from one scope in \(\cS\). A cell indicator, or a sum of cell indicators in a table, is an example. The data determine each batch total \(C_{ba}=\sum_i F_a(X_{bi})\). We want \(\EX\prod_{a=1}^s F_a\), even when no individual table contains all the arguments.

For \(\varnothing\ne D\subseteq [s]\), write \(\kappa_D\) for the corresponding joint cumulant, the derivative once in each \(t_a\), \(a\in D\), of \(\log\EX \exp(\sum_a t_a F_a)\) at zero. Let \(\Pi(D)\) denote the partitions of \(D\) and \(\Pi_{\ge2}(D)\) those with no singleton blocks. Differentiating the exponential of the cumulant generating function gives the moment identity
\begin{equation}\label{eq:moments}
 \EX\prod_{a\in D}F_a=\sum_{\pi\in\Pi(D)}\prod_{B\in\pi}\kappa_B.
\end{equation}
Independence adds log generating functions. Centering changes only the first derivatives. This supplies a triangular system of equations for cumulants of all orders, including orders higher than the number of variables in any one table.

Write \(\mu_a=\EX F_a\), \(Y_{ba}=(C_{ba}-m_b\mu_a)/\sqrt{m_b}\), and \(w_{bj}=m_b^{1-j/2}\). For \(j=|D|\ge2\), the joint cumulant of \((Y_{ba})_{a\in D}\) is \(w_{bj}\kappa_D\). Applying~\eqref{eq:moments} to the centered vector gives
\begin{equation}\label{eq:triangular}
 \EX\prod_{a\in D}Y_{ba}
 = w_{bj}\kappa_D+
 \sum_{\substack{\pi\in\Pi_{\ge2}(D)\\|\pi|\ge2}}
 m_b^{|\pi|-j/2}\prod_{B\in\pi}\kappa_B .
\end{equation}
Thus a product of two centered counts estimates a covariance after scaling. At order four one must remove the three products of pair covariances. Summing normalized fourth powers without this correction would estimate the wrong parameter.

\key{Estimator.}
Use \(\wh\mu_a=\sum_b C_{ba}/T_1\) for the singleton cumulants. Form \(\wh Y_{ba}\) with \(\wh\mu_a\) in place of \(\mu_a\). In increasing order of \(j=|D|\ge2\) compute
\begin{equation}\label{eq:estimator}
 \wh\kappa_D=\frac{1}{T_j}\sum_b w_{bj}
 \left(\prod_{a\in D}\wh Y_{ba}-
 \sum_{\substack{\pi\in\Pi_{\ge2}(D)\\|\pi|\ge2}}
       m_b^{|\pi|-j/2}\prod_{B\in\pi}\wh\kappa_B\right).
\end{equation}
Here \(T_j=\sum_b w_{bj}^2\). The coefficients are those of a one-parameter least-squares fit to the residual in~\eqref{eq:triangular}. No variance model is required. Insert the estimates into~\eqref{eq:moments}.

\begin{proposition}[Unequal batch sizes]\label{prop:moment}
For fixed \(s\) and bounded functions as above, whenever \(T_s\ge1\),
\[
 \|\wh\kappa_D-\kappa_D\|_{L_q}\le C_q T_{|D|}^{-1/2}
 \quad(\varnothing\ne D\subseteq [s],\ 2\le q<\infty).
\]
The product moment estimate has \(L_q\) error at most \(C'_q T_s^{-1/2}\). Constants may depend on \(s,q\) and the function bounds, but are uniform in the row law and the batch sizes.
\end{proposition}

\clearpage
\begin{proof}
We use an elementary moment bound. If \(V_b\) are independent, centered and bounded in every fixed \(L_q\) uniformly over \(b\), then
\begin{equation}\label{eq:weighted}
 \left\|\sum_b a_b V_b\right\|_{L_q}\le C_q\left(\sum_b a_b^2\right)^{1/2}.
\end{equation}
For even \(q\), expand the moment. Only index patterns with multiplicities \(u\ge2\) survive. For each such multiplicity use \(\sum_b|a_b|^u\le(\sum_b a_b^2)^{u/2}\), dropping the distinct-index restrictions for an upper bound. The number of patterns depends only on \(q\). Other \(q\) follow by increasing to the next even integer.

Applied to centered rows,~\eqref{eq:weighted} proves the singleton claim and bounds every fixed moment of \(Y_{ba}\) uniformly. H\"older's inequality gives the same uniform bounds for fixed products. For \(j\ge2\) first suppose that the means and all lower cumulants in~\eqref{eq:estimator} are known. The oracle expression is unbiased by~\eqref{eq:triangular}. Applying~\eqref{eq:weighted} to its centered products across batches bounds its \(L_q\) error by \(C_q T_j^{-1/2}\).

We next control the use of the same estimated mean in every batch. Put \(\delta_a=\wh\mu_a-\mu_a\). Each term of \(\prod_{a\in D}\wh Y_{ba}-\prod_{a\in D}Y_{ba}\) involves a nonempty \(L\subseteq D\) of size \(u\) and equals
\[
 R_b=(-1)^u m_b^{u/2}\prod_{a\in L}\delta_a \prod_{a\in D\setminus L}Y_{ba}.
\]
H\"older's inequality at higher fixed orders gives \(\|R_b\|_{L_q}\le C_q (m_b/T_1)^{u/2}\). By the triangle inequality in \(L_{q/2}\),
\[
 \left\|\left(\sum_b R_b^2\right)^{1/2}\right\|_{L_q}^2
       \le\sum_b\|R_b\|_{L_q}^2\le C_q^2\sum_b(m_b/T_1)^u\le C_q^2.
\]
No independence of the estimated means and the \(Y\)'s is used. Cauchy--Schwarz with the vector \(w_{\cdot j}/T_j\) bounds the effect by \(C_q T_j^{-1/2}\).

Finally fix a partition in the inner sum of~\eqref{eq:estimator}. Write \(v_b=m_b^{|\pi|-j/2}=\prod_{B\in\pi}w_{b,|B|}\). Every factor is at most one. For each block \(B\in\pi\),
\begin{equation}\label{eq:weights}
  \frac{\sum_b w_{bj}v_b}{T_j}
 \le \frac{\sqrt{T_j}\sqrt{\sum_b v_b^2}}{T_j}
 \le \sqrt{\frac{T_{|B|}}{T_j}} .
\end{equation}
Induct on order, proving all finite \(q\) at each step. Telescope the difference of the two products of lower cumulants, replacing one block at a time. The error for that block is bounded in \(L_{q|\pi|}\) by \(C T_{|B|}^{-1/2}\). All other factors are bounded in that norm since \(T_{|B|}\ge T_s\ge1\). H\"older and~\eqref{eq:weights} give the required estimate. The same product argument in~\eqref{eq:moments} completes the proof.
\end{proof}

\subsection{One consistent set of low-order tables}\label{sec:lift}

For each coordinate choose a baseline category. For every nonempty \(U\) of size at most \(k+1\) and assignment \(x_U\) with all entries nonbaseline, estimate the moment \(\mu_{U,x_U}=P(X_U=x_U)\) once. Choose a minimum cover of \(U\) and assign each coordinate to one covering table. This partitions \(U\) into \(s=r(U)\) nonempty pieces. The indicators of the prescribed cells on these pieces give \(F_1,\ldots,F_s\) in Proposition~\ref{prop:moment}. Every total is obtained by summing cells of an available table. Fix ties independently of the data.

Use inclusion--exclusion to recover entries containing baseline values, setting the empty moment to one. In particular every lower marginal shared between two reconstructed tables uses the same estimates. The maximum cell error is \(O_p(T_{\Rstar}^{-1/2})\) because the list is fixed. Equivalent coordinates, such as products of signs on binary variables, give the same rate when used consistently across scopes.

\clearpage
\subsection{Recovering every DAG in the equivalence class}\label{sec:score}

Let \(\cG_k\) be the finite set of labeled DAGs with maximum indegree at most \(k\). For any strictly positive joint law \(R\) define
\begin{equation}\label{eq:score}
 S_R(G)=\sum_{i=1}^{d}H_R(X_i\mid X_{\Pa_G(i)}),\qquad
 q_{G,R}(x)=\prod_i R(x_i\mid x_{\Pa_G(i)}).
\end{equation}
We use natural logarithms. Reverse topological summation normalizes \(q_{G,R}\), and expansion yields
\begin{equation}\label{eq:KL}
 S_R(G)-H_R(X_O)
    =\KL(R\Vert q_{G,R})
    =\min_{Q\ {\rm factoring\ over}\ G}\KL(R\Vert Q).
\end{equation}
The minimum follows by optimizing each conditional row separately. Only the score on the left of the subtraction in~\eqref{eq:KL} is needed. It uses tables of size at most \(k+1\), even when the joint entropy is unknown.

Algorithm 1 establishes achievability. Section~\ref{sec:compute} gives a practical alternative and Section~\ref{sec:evidence} tests both on the same releases.

\infobox{\noindent\textbf{Algorithm 1. Baseline for a common covering layout}\\[3pt]
\small
\textbf{1.} Compute \(r(U)\) for all required scopes. Estimate the shared cell moments by~\eqref{eq:estimator} and~\eqref{eq:moments}. Recover the tables as in Section~\ref{sec:lift}.\\[2pt]
\textbf{2.} If a table has a negative entry, declare failure. Otherwise use \(0\log 0=0\) and form each conditional entropy as the difference of two joint entropies. Evaluate \(\wh S(G)\) from~\eqref{eq:score}.\\[2pt]
\textbf{3.} Put \(T=T_{\Rstar}\), \(\lambda_T=\log(1+T)/T\). Keep every \(G\in\cG_k\) with \(\wh S(G)\le\min_{G'}\wh S(G')+\lambda_T\). Return all retained graphs with the fewest arrows.}

\key{Why the tolerance can be smaller than the cell error.}
For analysis, complete the estimated nonbaseline moments of orders at most \(k+1\) with the \emph{true} higher moments. Invert the full linear transform. The resulting signed table \(R\) has unit mass and
\(\|R-P\|_\infty=O_p(T^{-1/2})\). With probability tending to one it is strictly positive and reproduces all computed tables. The algorithm never needs the unknown entries of this completion. On that event \(\wh S(G)=S_R(G)\).

Call \(G\) fitting when \(P\) factors over it. For every fitting graph, using~\eqref{eq:KL},
\[
 0\le S_R(G)-H_R(X_O)\le\KL(R\Vert P)
 \le\sum_x (R(x)-P(x))^2/P(x)=O_p(T^{-1}).
\]
For nonfitting graphs the limiting gap is strictly positive by~\eqref{eq:KL}. Since \(T\lambda_T\to\infty\) and \(\lambda_T\to0\), the retained set equals all fitting graphs with probability tending to one.

\key{Why sparsity recovers the class.}
Any missing adjacency in a fitting DAG gives a separating set consisting of the parents of one endpoint, by the local Markov property. A true adjacency is d-connected for every such set. Faithfulness thus forces every fitting graph to contain the true skeleton. The sparsest fitting graphs have exactly that skeleton. On an unshielded triple every separating set for its endpoints includes the middle vertex for a noncollider and excludes it for a collider. The fitting graph supplies such a separation valid under \(P\), so its colliders agree with the truth. Conversely every equivalent DAG fits. Covered reversals connect equivalent DAGs and exchange the two endpoint indegrees~\cite{covered}, so none is excluded by the indegree bound. This proves Theorem~\ref{th:main}(i)\(\Rightarrow\)(ii). Assertion (ii) implies (iii) by taking a skeleton.
\clearpage
\section{Testing two laws from a batch}\label{sec:testing}

We characterize the information retained about two row laws \(P,Q\) on the same finite product alphabet. There is no graphical assumption here. Suppose first that all coordinates are covered. Let \(P^{[m]},Q^{[m]}\) be the laws of the simultaneous count tables from one batch of size \(m\). For two probability masses \(p,q\) write
\[
 \rho(p,q)=\sum_x\sqrt{p(x)q(x)},\qquad
 \bD(p,q)=-\log\rho(p,q),\qquad
 h^2(p,q)=\sum_x(\sqrt{p(x)}-\sqrt{q(x)})^2=2(1-\rho).
\]
Here \(\bD\) is the Bhattacharyya distance. With \(\TV(p,q)=\tfrac12\sum_x|p(x)-q(x)|\), the minimum sum of the two testing errors equals \(1-\TV\), and
\begin{equation}\label{eq:testing}
 1-\sqrt{1-\rho^2}\ \le\ 1-\TV\ \le\ \rho .
\end{equation}
These inequalities follow from Cauchy--Schwarz and \(\min(p,q)\le\sqrt{pq}\) cell by cell.

\begin{theorem}[Uniform comparison of count laws]\label{th:distance}
Fix \(\delta>0\). For all \(P,Q\) with every row mass at least \(\delta\), put
\begin{equation}\label{eq:weightednorm}
 W_m(P,Q)=\sum_{\varnothing\ne U\subseteq O}m^{2-r(U)}
                       \sum_{x_U}\big(P_U(x_U)-Q_U(x_U)\big)^2 .
\end{equation}
There exist constants \(0<c\le C<\infty\), depending only on the alphabet, the layout and \(\delta\), such that for every integer \(m\ge1\),
\begin{equation}\label{eq:scale}
      c\,W_m(P,Q)\ \le\ \bD(P^{[m]},Q^{[m]})\ \le\ C\,W_m(P,Q).
\end{equation}
For an incomplete layout omit uncovered sets, i.e., those with \(r(U)=\infty\). The same comparison holds.
\end{theorem}

\noindent
For an incomplete layout apply the complete-coverage result to the marginal on \(\bigcup\cS\). Its cell masses are at least \(\delta\). An empty layout conveys zero information. For fixed alphabets there are finitely many layouts, so the constants can even be chosen simultaneously over layouts.

\key{From one batch to a test.}
Affinities multiply over independent batches. Write \(W=\sum_b W_{m_b}(P,Q)\) using the respective layouts. By~\eqref{eq:testing} and \(1-\sqrt{1-u}\ge u/2\), the type I and II errors satisfy
\begin{equation}\label{eq:totalerror}
 \tfrac12\exp(-2CW)\ \le\ \inf_{\text{tests}}(\alpha+\beta)\
 \le\ \exp(-cW).
\end{equation}
In particular two simple hypotheses, even varying with \(n\) subject to the same \(\delta\), admit consistent tests exactly when \(W\to\infty\).

\key{Fixed pair and layout.}
For two distinct strictly positive laws and a covering layout define
\begin{equation}\label{eq:first}
 \ell=\ell(P,Q)=\min\{r(U):P_U\ne Q_U\}.
\end{equation}
A term at order \(\ell\) is nonzero and the remaining nonzero terms have no greater weight. Hence \(\bD(P^{[m]},Q^{[m]})\asymp m^{2-\ell}\) and \(W\asymp T_\ell\), with constants now allowed to depend on the pair. This specialization suffices for the necessity in Theorem~\ref{th:main}.

\key{At the threshold.}
For \(\ell\ge3\), Appendix~\ref{app:critical} computes the leading constant \(V/8\) in the one-batch distance. If the smallest batch size tends to infinity and \(T_\ell\to a\in(0,\infty)\), the optimal equal-prior error tends to \(\Phi(-\sqrt{aV}/2)\), where \(\Phi\) is the standard normal distribution function. For the singleton design in Figure~\ref{fig:access}, \(V=7/108\).

\clearpage
\subsection{The lower bound on distance}

Let \(A=\sqrt m\max_{U:r(U)=1}\|P_U-Q_U\|_\infty\). All cells defining \(A\) are directly available by summation within one table. As \(m\ge1\), we have \(A^2\le W_m\le C_1(A^2+1)\).

\key{Large differences in the means.}
Threshold the frequency of a cell realizing the maximum halfway between its two means. Hoeffding's inequality~\cite{hoeffding} bounds each error by \(\exp(-A^2/2)\). Splitting the affinity over the two decision events and applying Cauchy--Schwarz yields \(\rho\le 2\exp(-A^2/4)\). When \(A\ge3\), this gives \(\bD\ge c_1 W_m\).

\key{Bounded differences in the means.}
Suppose \(A\le3\). Fix a cell \(x_U\) and use the indicator functions \(F_1,\ldots,F_s\) of its \(s=r(U)\) pieces as in Section~\ref{sec:lift}. Under both laws define the same observable vector
\[
             Y_a=\frac{\sum_{i=1}^m F_a(X_i)-m\EX_P F_a}{\sqrt m}.
\]
The mean shift under \(Q\) is at most three in absolute value. All moments of \(Y\) of a fixed order are bounded under either law by~\eqref{eq:weighted} and H\"older's inequality. For every product \(g(Y)\) of distinct coordinates, Cauchy--Schwarz gives
\begin{equation}\label{eq:gtest}
 |\EX_P g-\EX_Q g|^2
  \le 2h^2(P^{[m]},Q^{[m]})\left(\EX_P g^2+\EX_Q g^2\right).
\end{equation}
Indeed, factor the difference of the two count masses as a difference of squares. Cumulants are fixed polynomials in the moments by triangular inversion of~\eqref{eq:moments}. They are Lipschitz on this bounded set. For any nonempty block \(B\subseteq[s]\), the difference in cumulants of \(Y\) is the corresponding difference for the row functions times \(m^{1-|B|/2}\). The common centering cancels even for singletons. Consequently
\[
        m^{1-|B|/2}|\kappa_{B,P}-\kappa_{B,Q}|\le C_2 h(P^{[m]},Q^{[m]}).
\]
The row cumulants themselves are bounded. Apply~\eqref{eq:moments} to the product of the \(s\) row functions and telescope each product of cumulants. Since \(m^{1-s/2}\le m^{1-|B|/2}\),
\[
 m^{1-s/2}|P_U(x_U)-Q_U(x_U)|\le C_3 h(P^{[m]},Q^{[m]}).
\]
Squaring and summing proves \(W_m\le C_4 h^2\le 2 C_4\bD\).

\subsection{Coordinates without redundant constraints}\label{sec:lattice}

Let \(\cD=\{U\ne\varnothing:r(U)=1\}\). For \(U\in\cD\) and a nonbaseline assignment \(a_U\), define \(Z_{U,a_U}=\id\{X_U=a_U\}\). The reported tables and the sums of this vector of length \(p=\sum_{U\in\cD}\prod_{i\in U}(|\cX_i|-1)\) determine each other by inclusion--exclusion. Every monomial of degree at most \(j\) in \(Z\) depends on coordinates covered by at most \(j\) scopes. Conversely, a cell on any such union has an indicator that is a product of at most \(j\) affine functions of \(Z\), one per piece. Thus \(\ell\) in~\eqref{eq:first} is exactly the first differing moment degree. This property is invariant under invertible linear changes of coordinates.

\clearpage
\subsection{An integer basis and a uniform overlap bound}\label{sec:overlap}

The support of \(Z\) contains zero, from the all-baseline row. Form a square matrix with one column for each \((U,a_U)\) by evaluating \(Z\) on the row equal to \(a_U\) on \(U\) and baseline elsewhere. In increasing order of \(|U|\), the matrix is triangular with diagonal one. Its inverse is integral. Applying that inverse to the column vector \(Z\) gives integer coordinates \(Z'\) whose common support includes \(0,e_1,\ldots,e_p\), where \(e_i\) are the coordinate vectors. Each of these points has probability at least \(\delta\). This will let us extract independent binomial noise from other rows in Section~\ref{sec:smoothing}.

\key{A coarse upper bound.}
We first show, uniformly over the row laws in Theorem~\ref{th:distance},
\begin{equation}\label{eq:overlap}
                 \bD(P^{[m]},Q^{[m]})\le C_5(1+A^2).
\end{equation}
Deterministic processing can only increase affinity, by Cauchy--Schwarz on each fiber. Thus the distance is at most \(m\bD(P,Q)\le m\log(1/\delta)\). This suffices for bounded \(m\) and when \(A\ge a_0\sqrt m\) for any fixed \(a_0>0\). We now choose \(a_0\) small and handle the remaining case.

Augment the original \(Z\) by nonbaseline indicators for all missing subsets, for a total of \(D=|\cX|-1\) nonconstant coordinates. The full integer sums and the full histogram determine each other integrally when \(m\) is given. Vary the \(p\) released coordinates independently over integers within \(\sqrt m\) of their expected sums under \(P\). There are \(\Theta(m^{p/2})\) choices. For either law \(L\in\{P,Q\}\) and each choice, vary the other coordinates within \(\sqrt m\) of their own expected sums under \(L\). This gives \(\Theta(m^{(D-p)/2})\) distinct completions per release.

After inclusion--exclusion, each histogram proportion in a completion \(R\) differs from its probability under \(L\) by at most \(C_6(1+A)/\sqrt m\). The constant is a norm bound on a fixed linear inverse. Taking \(a_0\) small enough and \(m\) large enough makes every proportion at least \(\delta/2\), so all these integer completions are valid. Furthermore
\[
 m\KL(R\Vert L)\le m\sum_x(R(x)-L(x))^2/L(x)\le C_7(1+A^2).
\]
Stirling's inequalities give the following bound on the probability of each full histogram,
\[
 m!\prod_x\frac{L(x)^{mR(x)}}{(mR(x))!}
      \ge c_2 m^{-D/2}\exp\big(-C_7(1+A^2)\big).
\]
Summing over the completions gives each selected release mass at least \(c_3m^{-p/2}\exp(-C_7(1+A^2))\) under either law. Summing the smaller masses proves~\eqref{eq:overlap} by~\eqref{eq:testing}.

\key{Why this suffices away from zero.}
For any fixed \(w_0>0\) and \(W_m\ge w_0\), the inequality \(A^2\le W_m\) absorbs the additive constant in~\eqref{eq:overlap}. The upper bound for arbitrarily small \(W_m\) requires a sharper estimate, developed next.

\key{A support counterexample.}
Release the singleton counts of two fair signs. Under independence the counts agree with probability \(4^{-m}\binom{2m}{m}=O(m^{-1/2})\) by the binomial identity for \(\sum_j\binom mj^2\). If the second sign always copies the first, the counts agree surely. Here \(\ell=2\) and a single large batch distinguishes the pair consistently. The copy law has structural zeros. Thus removing positivity can invalidate Theorem~\ref{th:distance} for a specified pair. Enlarging the class still leaves the positive witnesses for the graph impossibility result.
\clearpage
\section{A discrete smoothing bound}\label{sec:smoothing}

We now show \(h^2(P^{[m]},Q^{[m]})\le C W_m\) uniformly. A weak central limit theorem would lose the required rate when several low moments agree. We instead extract a product of fair binomials and use the exact squared norm of a finite difference. The argument works in fixed dimension and permits negative integer coordinates after the change of basis in Section~\ref{sec:lattice}.

\key{Proof outline.}
A direction involving \(r\) scopes has vanishing moments through degree \(r-1\). On the integer lattice this gives a sum of differences of order at least \(r\). Lemma~\ref{lem:bin} bounds the cost of each difference after convolution. Lemma~\ref{lem:replace} uses that bound for one changed row. The last step supplies the convolution from the other rows and changes all \(m\) rows one at a time. The resulting factor \(m^2\) in squared distance multiplies the smoothing factor \(m^{-r}\).

\subsection{How much a binomial smooths a signed measure}

Write \(b_N(u)=2^{-N}\binom Nu\) on \(0\le u\le N\) and zero elsewhere. Define \(\nabla f(u)=f(u-1)-f(u)\), and let \(B_N=b_N^{\otimes p}\) be the product law on \(\ZZ^p\). We write \(*\) for convolution. The following identity is a normalization of Krawtchouk orthogonality~\cite{griffiths,roos}.

\begin{lemma}[Finite differences of the fair binomial]\label{lem:bin}
For integers \(a,N\ge0\),
\begin{equation}\label{eq:kraw}
 \sum_{u=0}^{N+a}\frac{(\nabla^a b_N(u))^2}{b_{N+a}(u)}
  =\frac{4^a}{\binom{N+a}{a}}.
\end{equation}
\end{lemma}
\begin{proof}
Let \(L=N+a\) and let \(R_1,\ldots,R_L\) be independent fair signs. Write \(V\) for the number of positive signs. The coefficient of \(z^u\) in
\[
  \EX\!\left[z^V\prod_{i=1}^{a}R_i\right]
    =2^{-a}(z-1)^a\big((1+z)/2\big)^N
\]
equals \(2^{-a}\nabla^a b_N(u)\). Dividing by \(b_L(u)\) gives the conditional expectation of the sign product given \(V=u\). By exchangeability, this conditional expectation is the average over all \(\binom La\) products of \(a\) distinct signs. The average depends only on \(V\). Different products are orthogonal with squared norm one. The second moment of their average is therefore \(1/\binom La\).
\end{proof}

\subsection{Decomposing the difference of the row laws}

For each nonempty \(U\) and nonbaseline assignment \(a_U\), let
\[
  E_{U,a}(x)=\prod_{i\in U}\big(\id\{x_i=a_i\}-\id\{x_i=0_i\}\big)
                 \prod_{i\notin U}\id\{x_i=0_i\},
       \quad d_{U,a}=P_U(a_U)-Q_U(a_U),
\]
where \(0_i\) is the baseline. Summing \(E_{U,a}(x)\id\{x_V=b_V\}\) over all \(x\) gives one when \((U,a)=(V,b)\) and zero for any other nonbaseline assignment. Indeed, a coordinate in \(U\setminus V\) cancels and one in \(V\setminus U\) forces a zero. The signed measures have mass zero. Since all nonbaseline moments and total mass determine a law, we obtain the exact expansion
\begin{equation}\label{eq:basis}
                   P-Q=\sum_{U,a} d_{U,a} E_{U,a}.
\end{equation}

Write \(P',Q',D_{U,a}\) for the images of \(P,Q,E_{U,a}\) under the integer coordinate map \(Z'\) of Section~\ref{sec:overlap}. Every monomial of degree less than \(r(U)\) in \(Z'\) has integral zero against \(D_{U,a}\). Expand in the original coordinates. Each term omits some coordinate of \(U\) because too few scopes are used, so its signed sum cancels. This cancellation is the point at which the table cover enters the distance bound.

\clearpage
\begin{lemma}[A smoothed signed direction]\label{lem:replace}
Let \(D\) be a fixed signed measure of finite support on \(\ZZ^p\) annihilating monomials of total degree less than \(s\ge1\). Suppose \(L\) is a probability law assigning mass at least \(\delta\) to zero and to each point of the support of \(D\). Then
\begin{equation}\label{eq:signed}
       \sum_{x:(L*B_N)(x)>0}\frac{(D*B_N)(x)^2}{(L*B_N)(x)}
         \le C N^{-s}\qquad(N\ge1),
\end{equation}
where \(C\) may depend on \(D,\delta,p,s\) but is independent of \(L,N\).
\end{lemma}
\begin{proof}
Write \(D(z)=\sum_x D(x)z^x\) for the Laurent polynomial. Its mixed derivatives of total degree below \(s\) vanish at \(\mathbf1\), since falling factorial moments are linear combinations of raw moments of at most the same degree. Multiply by a monomial to clear negative powers, expand about \(\mathbf1\), and factor exactly \(s\) powers of \(z_i-1\) from each term. Expanding the residual polynomial and undoing the monomial shift gives a finite representation
\begin{equation}\label{eq:finite}
 D(z)=\sum_{\alpha,v}c_{\alpha,v}\,z^v\prod_{i=1}^{p}(z_i-1)^{\alpha_i},
 \qquad |\alpha|=s,\quad v\in\ZZ^p .
\end{equation}
The coefficients and shifts are independent of \(N\) and \(L\). Convolving with \(B_N\) turns each summand, up to its coefficient, into
\[
       D_{\alpha,v}(x)=\prod_i (\nabla^{\alpha_i} b_N)(x_i-v_i).
\]
On the central box \(A_N=\{x:N/4\le x_i\le 3N/4\ \forall i\}\), for all large \(N\),
\[
 \prod_i b_{N+\alpha_i}(x_i-v_i)\le C_{\alpha,v}B_N(x)
   \le (C_{\alpha,v}/\delta)(L*B_N)(x).
\]
For the first inequality, the ratio in one coordinate is
\[
 2^{-\alpha_i}\frac{(N+\alpha_i)!}{N!}
 \frac{x_i!}{(x_i-v_i)!}
 \frac{(N-x_i)!}{(N-x_i+\alpha_i+v_i)!}.
\]
It is bounded uniformly because all factorial arguments are of order \(N\), the shifts are fixed, and the net power is \(\alpha_i+v_i-(\alpha_i+v_i)=0\). Therefore, by~\eqref{eq:kraw} and the product structure,
\begin{equation}\label{eq:central}
 \sum_{x\in A_N}\frac{D_{\alpha,v}(x)^2}{(L*B_N)(x)}
  \le C'_{\alpha,v}\prod_i\frac{4^{\alpha_i}}{\binom{N+\alpha_i}{\alpha_i}}=O(N^{-s}).
\end{equation}
Cauchy--Schwarz on the fixed finite expansion gives the bound on the box. For the complement, let \(|D|\) be the total variation measure. The assumption implies \(|D|\le C_0 L\), so pointwise
\[
      (D*B_N)^2/(L*B_N)\le C_0(|D|*B_N)
\]
with \(0/0=0\). The right side is a finite sum of fixed shifts of \(B_N\), each with an exponentially small tail outside the box by Hoeffding's inequality. This domination also handles every bounded \(N\), with an enlarged constant.
\end{proof}

\clearpage
\subsection{Extracting the smoothing distribution}

\begin{proof}[Completion of the proof of Theorem~\ref{th:distance}]
We may assume all coordinates are covered. In the integer coordinates the experiment amounts to the \(m\)-fold convolution of \(P'\) or \(Q'\). Replace the \(m\) summands one at a time. In any adjacent pair of experiments the other \(m-1\) summands have the same laws on both sides, row by row. Let their sum have law \(L_m\).

\key{A common smoothing component.}
Both \(P'\) and \(Q'\) have mass at least \(\delta\) at \(0,e_1,\ldots,e_p\). From each law one can subtract the subprobability
\(\sum_{i=1}^p\epsilon(\delta_0+\delta_{e_i})/2\), for instance with \(\epsilon=\delta/(2p)\). Here \(\delta_x\) denotes a unit mass. Generate each of the other rows by independently selecting component \(i\) with probability \(\epsilon\) for each \(i\), or its residual component otherwise. The selected \(i\)-component supplies a fair coin in direction \(e_i\).

With probability at least \(1-C_1e^{-c_1m}\), every coordinate supplies at least \(N=\lfloor\epsilon(m-1)/2\rfloor\) independent fair coins, by a binomial tail bound and a union bound. Condition on the component selections and all residual randomness except the first \(N\) such coins per coordinate. On this event the background sum is a fixed shift of \(B_N\). The row to be replaced remains independent.

\key{One replacement.}
For a good selection with \(N\ge1\), shift back and use \((\sqrt u-\sqrt v)^2\le(u-v)^2/v\) for \(v>0\). By~\eqref{eq:basis}, Cauchy--Schwarz on a fixed number of terms and Lemma~\ref{lem:replace},
\begin{align}
 h^2(P'*B_N,Q'*B_N)
 &\le C_2\sum_{U,a}d_{U,a}^2\sum_x
         \frac{(D_{U,a}*B_N)(x)^2}{(Q'*B_N)(x)}\notag\\
 &\le C_3\sum_{U,a}d_{U,a}^2 N^{-r(U)} .
 \label{eq:replace}
\end{align}
The denominator satisfies the lemma because every point of the signed support is an image of at least one row of probability at least \(\delta\). On exceptional selections use contraction of \(h^2\) under a common random shift. The unsmoothed squared distance is at most \(\sum_x(P(x)-Q(x))^2/Q(x)\le C_4\sum_{U,a} d_{U,a}^2\), by the same expansion on the original alphabet.

Squared Hellinger distance is convex under mixing with common weights by Cauchy--Schwarz. For large \(m\), \(N\) is of order \(m\) and the exceptional probability is \(O(m^{-r(O)})\). Increasing the constant for bounded \(m\) gives
\[
            h^2(P'*L_m,Q'*L_m)\le C_5\sum_{U,a}d_{U,a}^2 m^{-r(U)} .
\]

\key{All replacements.}
The triangle inequality for \(h\) multiplies the one-step bound on \(h^2\) by at most \(m^2\), giving \(h^2(P^{[m]},Q^{[m]})\le C_5 W_m\). For \(W_m\le 1/C_5\), use \(-\log(1-h^2/2)\le h^2\). For larger \(W_m\) use~\eqref{eq:overlap}. The lower bound was proved in Section~\ref{sec:testing}.
\end{proof}

The constants can deteriorate with alphabet size and with \(1/\delta\). Appendix~\ref{app:fourier} gives a separate Fourier proof of the small-distance upper bound for a fixed pair with \(\ell\ge3\).
\clearpage
\section{Faithful distributions attaining the bound}\label{sec:converse}

To make Theorem~\ref{th:distance} a converse for graphical recovery, we must exhibit a difference in a recoverable graph feature at the hardest coverage order. An isolated high-order interaction on independent signs can violate faithfulness. We construct the perturbation at a different base law.

\begin{lemma}[A missing edge on any prescribed set]\label{lem:witness}
For any \(U\subseteq O\) of size \(k+1\), there exist \(P,Q\in\cP_k\) with different skeletons such that
\[
 P_V=Q_V\ \text{whenever } U\not\subseteq V,\qquad P_U\ne Q_U.
\]
\end{lemma}
\begin{proof}
First use binary signs on \(U\). For \(k=1\) take two independent fair signs and compare them with two correlated signs with fair marginals and full support. For \(k\ge2\), write \(U=\{A,C\}\cup W\). Place a complete ordered DAG on \(W\) and point every vertex of \(W\) toward both \(A\) and \(C\). There is no \(A,C\) edge. The only elementary d-separation is \(A\indep C\mid W\). The maximum indegree is \(k-1\).

A strictly positive parameter choice has exactly this independence outside a finite union of proper algebraic subsets of the open conditional probability cube. To see this directly, every unwanted elementary independence imposes polynomial equations. For adjacent endpoints, make one a noisy copy of the other and ignore all other arrows. They remain dependent given any subset of the other variables. For \(A,C\) given a proper subset of \(W\), make both noisy copies of the same omitted parent, with independent errors of probability less than \(1/2\) and greater than zero. Thus at least one polynomial for each unwanted independence is nonzero. Their zero sets cannot cover the open cube. Elementary independences suffice here since independence of two sets implies every endpoint independence with the same conditioning set. Denote the resulting faithful law by \(P_U\).

For small nonzero \(\epsilon\), let
\begin{equation}\label{eq:perturb}
                Q_U(x)=P_U(x)+\epsilon\prod_{i\in U}x_i .
\end{equation}
All proper marginals agree. The two conditional means of \(A,C\) given \(W=w\) stay fixed, whereas the conditional expectation of \(AC\) changes by \(4\epsilon\prod_{i\in W}w_i/P_W(w)\). This breaks the sole independence. Positivity and all existing dependencies persist by continuity for sufficiently small \(\epsilon\). The new law is faithful to a complete DAG of maximum indegree \(k\). Add the same independent fair signs outside \(U\) as isolated vertices in both graphs. Independence across components and faithfulness within each component give faithfulness of the product.

For larger prescribed alphabets, split each into two nonempty groups. Generate the sign first, then select a letter in its group by a strictly positive private randomization independent across coordinates given the signs. The letter determines the sign, and conditioning on the additional within-group randomness supplies no further information about other coordinates. Thus the conditional independences are unchanged in both directions. The marginal equalities persist and the difference on \(U\) remains visible after grouping.
\end{proof}

\begin{proof}[Theorem~\ref{th:main}, necessity]
If a coordinate is never released, compare an independent law with one having an edge to that coordinate and the same law on all remaining variables. Otherwise choose \(U\) attaining \(\Rstar\). Lemma~\ref{lem:witness} and monotonicity of \(r\) give \(\ell(P,Q)=\Rstar\). Along any subsequence with \(T_{\Rstar}\le M\), Theorem~\ref{th:distance} gives joint affinity at least \(e^{-CM}\). Turning a skeleton estimate into a test of the two skeletons and using~\eqref{eq:testing} bounds the larger error below by \((1-\sqrt{1-e^{-2CM}})/2>0\). This proves (iii)\(\Rightarrow\)(i).
\end{proof}

\clearpage
\subsection{Changing the layout across batches}\label{sec:changing}

Now let the known layout \(\cS_b\) vary deterministically across batches and stages. Define \(r_b(U)\) using that layout and set
\begin{equation}\label{eq:var}
 I_n(U)=\sum_{b:r_b(U)<\infty}m_b^{2-r_b(U)},\qquad
 I_{*,n}=\min_{|U|=k+1} I_n(U) .
\end{equation}
An empty sum is zero. For a common layout \(I_n(U)=T_{r(U)}\) and \(I_{*,n}=T_{\Rstar}\). In general, summing~\eqref{eq:weightednorm} over the independent batches gives exactly
\begin{equation}\label{eq:energy}
                     W=\sum_{U\ne\varnothing}I_n(U)\|P_U-Q_U\|_2^2 .
\end{equation}

\begin{corollary}[Heterogeneous layouts]\label{cor:vary}
For the varying designs, both graph recovery statements of Theorem~\ref{th:main} hold exactly when \(I_{*,n}\to\infty\).
\end{corollary}
\begin{proof}
For each target \(U\), group the batches by identical layout. There are at most \(L\) possible groups with \(L\) fixed by \(d\). Use a group contributing the largest amount to \(I_n(U)\), at least \(I_n(U)/L\). The choice depends only on the design. Estimate a target cell in that group by Proposition~\ref{prop:moment}, giving \(L_q\) error at most \(C_q I_n(U)^{-1/2}\) once \(I_n(U)\ge L\). If the group omits coordinates outside \(U\), apply the proposition to its covered coordinates. Since \(I_n(U)\) is nonincreasing under set inclusion, all required cells have this bound with \(I_{*,n}\). Use one estimate per nonbaseline cell and Algorithm 1 with \(T=I_{*,n}\). The proof in Section~\ref{sec:score} allows arbitrary dependence among estimates.

Conversely, if \(I_{*,n}\) fails to diverge, some fixed \((k+1)\)-set \(U\) has bounded \(I_n(U)\) along a subsequence by finiteness. For the laws in Lemma~\ref{lem:witness} only supersets of \(U\) can contribute to~\eqref{eq:energy}, so \(W\le C I_n(U)\). Apply~\eqref{eq:totalerror}.
\end{proof}

\key{Example.}
Take \(d=4,k=2\). Publish one triple per batch and rotate among \(ABC\), \(ABD\), \(ACD\) and \(BCD\). No single batch covers every coordinate. If the total number of rows for each triple diverges, direct counts suffice. If \(BCD\) is never published in this design, \(I_n(BCD)=0\) regardless of the sample size. Taking the union of scopes across unrelated batches would give the wrong answer.

\key{Almost sure recovery.}
There is also a strong form for sufficiently fast growth. Fix \(P\) and write \(T=I_{*,n}\). For a tolerance \(0<\lambda\to0\), the proof in Section~\ref{sec:score} succeeds whenever the maximum moment error is below \(c_P\sqrt\lambda\) for a sufficiently small fixed \(c_P>0\) and all large \(n\). This follows from the quadratic divergence bound for fitting graphs and the fixed gap for every other graph. Proposition~\ref{prop:moment}, the group argument and Markov's inequality give error probability at most \(C_{P,q}(T\lambda)^{-q/2}\). If \(T\ge n^\gamma\) eventually for some \(\gamma>0\), choose \(\lambda=T^{-1/2}\) and \(q>4/\gamma\). The errors are summable, so recovery is eventually exact almost surely under any coupling across stages. This includes a single fully covering release of size \(n\) at each stage.

\clearpage
\subsection{Finite-sample risk of an individual cell}\label{sec:risk}

The same information scale determines the minimax squared error for each requested cell. We allow the changing layouts of~\eqref{eq:var}, including designs that omit a coordinate.

\begin{theorem}[Risk of a reported or reconstructed cell]\label{th:risk}
Fix \(1\le |U|\le k+1\) and an assignment \(x_U\). There are constants \(c,C>0\), independent of the design, such that
\begin{equation}\label{eq:risk}
 \frac{c}{1+I_n(U)}
 \le\inf_{\wh p}\sup_{P\in\cP_k}\EX_P\!\left[\big(\wh p-P_U(x_U)\big)^2\right]
 \le\frac{C}{1+I_n(U)}.
\end{equation}
The infimum is over all estimators using the reported counts. The upper bound holds over all row laws on the alphabet.
\end{theorem}
\begin{proof}
When \(I_n(U)\ge L\), use the largest contributing group in Corollary~\ref{cor:vary} and Proposition~\ref{prop:moment} with \(q=2\). For \(I_n(U)<L\) use the constant \(1/2\) and increase \(C\).

For \(|U|\ge2\) use Lemma~\ref{lem:witness} with indegree bound \(|U|-1\), replacing its perturbation by \(t\) for \(0<t\le t_0\). For two signs perturb the uniform law in the pair-product direction. For \(|U|=1\) perturb a single independent coordinate. After any fixed alphabet refinement this gives an affine family \(P_t=P_0+tD\), including its base \(P_0\), in \(\cP_k\) with all row masses bounded away from zero. The target cell changes by \(a t\) in absolute value for some \(a>0\), since each assigned letter has positive probability within its sign group.

Only marginals on supersets of \(U\) change. Their differences are \(O(t)\). By~\eqref{eq:energy} and Theorem~\ref{th:distance}, the distance between the two full report laws is at most \(C_0t^2 I_n(U)\), uniformly over \(t\). Choose \(t=b/\sqrt{1+I_n(U)}\) with \(0<b\le t_0\) small enough to ensure \(\TV\le h\le\sqrt{2\bD}\le1/2\).

Test by choosing the target value closer to an arbitrary estimate. The sum of the two error probabilities is at least \(1/2\), and a testing error entails squared loss at least \(a^2t^2/4\). The larger risk is at least \(a^2t^2/16\), as required.
\end{proof}

\key{Uniformity of graph recovery.}
For \(|U|\ge2\) the two laws just used have different skeletons. With \(t\) chosen as above, the larger skeleton error is at least \(1/4\) at every stage. No estimator is uniformly consistent over \(\cP_k\), even when all joint counts are reported. This is compatible with Theorem~\ref{th:main}, which fixes the true law before taking the limit.

\key{Two specified alternatives approaching each other.}
For this same family the term for \(U\) alone bounds \(W\) below by \(a^2t^2 I_n(U)\). Equation~\eqref{eq:totalerror} therefore gives an exact detection condition for discriminating \(P_0\) from a specified \(P_{t_n}\) with \(0<t_n\le t_0\),
\[
                         t_n^2 I_n(U)\ \longrightarrow\ \infty .
\]
This statement concerns two given laws. A guarantee for uniformly learning an unknown graph would require a separation condition across the entire class.
\clearpage
\section{Finite-sample recovery}\label{sec:finite}

The graph problem has two separate scales. The reports determine the accuracy of local probabilities. The row law determines how much a change in those probabilities can alter a graph comparison. Bounding two entropies separately loses a cancellation at a fitting graph. We quantify that cancellation using only local tables.

\subsection{Coordinates and a score perturbation bound}

Put \(b_i=|\cX_i|\), \(b_U=\prod_{i\in U}b_i\) and
\(\cF=\{U:1\le |U|\le k+1\}\). On each alphabet choose the constant one and an orthonormal basis of mean-zero contrasts under the \emph{uniform} law. Products with support exactly \(U\) give \(n_U=\prod_{i\in U}(b_i-1)\) functions. Stack the nonconstant products for \(U\in\cF\) into \(\phi\) and write \(\theta=\EX_P\phi\). For binary variables these are products of signs. Write
\[
 \eta=\min_{U\in\cF,x_U}P_U(x_U),\quad
 \sigma=\lambda_{\min}(\Cov_P\phi),\quad
 \Delta_G=\KL(P\Vert q_{G,P}),\quad
 \Delta=\min_{G:\Delta_G>0}\Delta_G ,
\]
where the minimum of the empty set is \(+\infty\). Full support implies \(\eta,\sigma>0\). Indeed, for any coefficients \(v\), minimizing \(\EX_P(v^\top\phi-c)^2\) over \(c\) gives at least \(b_O\min_x P(x)\|v\|_2^2\) by uniform orthogonality.

Let \(z\) be any contrast vector inducing nonnegative tables on \(\cF\) with the constant coefficient fixed at one. Overlaps agree by construction. A global joint extension is unnecessary. Use \(S_z\) for the corresponding entropy score and set
\[
 a^2=2\{1+d\log(1/\eta)\}/\sigma,\qquad b=d/\eta,\qquad e=\|z-\theta\|_2.
\]

\begin{lemma}[Comparing with a fitting graph]\label{lem:gap}
For any fitting \(G_0\) and any \(G\in\cG_k\),
\begin{equation}\label{eq:quad}
 \left| S_z(G)-S_z(G_0)-\Delta_G\right|
 \le a e\sqrt{\Delta_G}+b e^2 .
\end{equation}
\end{lemma}
\begin{proof}
For scope \(A\), let \(p_A=P_A\) and \(u_A\) be its reconstruction. Parseval gives
\(b_A\|u_A-p_A\|_2^2=\sum_{\varnothing\ne V\subseteq A}\|z_V-\theta_V\|_2^2\le e^2\).
Use the exact identity
\[
 H(u_A)-H(p_A)=-\langle u_A-p_A,\log p_A\rangle-\KL(u_A\Vert p_A).
\]
In each conditional entropy the difference of the two divergences lies between zero and \(e^2/\eta\) by marginalization and the chi-squared upper bound. Each graph has a remainder in \([-be^2,0]\), hence their difference has magnitude at most \(be^2\).

The linear difference is the contrast error paired with the nonconstant coefficients \(v\) of \(\ell=\log(P/q_{G,P})\), since \(P=q_{G_0,P}\). This log ratio is a sum of local functions. It satisfies \(\ell\le L=d\log(1/\eta)\), \(\EX_P\ell=\Delta_G\) and \(\EX_P\exp(-\ell)=1\). For \(x\le L\),
\(x^2\le 2(1+L)(x+\exp(-x)-1)\). For \(x\ge0\) integrate \(1-\exp(-t)\ge t/(1+t)\) from zero to \(x\). For \(x<0\) expand the exponential. Thus
\(\sigma\|v\|_2^2\le\Var_P\ell\le 2(1+L)\Delta_G\). Cauchy--Schwarz proves the claim.
\end{proof}

\clearpage
\subsection{How to price extra graph structure}

Let \(\mathcal D(G)\) contain the sets \(U\in\cF\), \(|U|\ge2\), for which some vertex in \(U\) has all other members as parents. Such a vertex is unique by acyclicity. In particular the pairs in \(\mathcal D(G)\) are exactly the edges. Assign nonnegative prices \(w_U\), strictly positive for pairs, and define
\begin{equation}\label{eq:prices}
 \Pi(G)=\sum_{U\in\mathcal D(G)} w_U,\qquad
 \gamma=\min_{|U|=2}w_U,\qquad
 B\ge\max_{G\in\cG_k}\Pi(G).
\end{equation}
One may take \(B=\sum_U w_U\), or sum the maximum local price over parent sets of each vertex. For a common edge price with all higher prices zero, \(B=\gamma\{kd-k(k+1)/2\}\) suffices by topological ordering.

\key{Inclusion property.}
If \(G_0\) is true and \(G\) fits, then \(\mathcal D(G_0)\subseteq\mathcal D(G)\). Indeed, take \(U\in\mathcal D(G_0)\) with child \(v\), and let \(j\) be last in \(U\) in a topological ordering of \(G\). If \(j=v\), skeleton inclusion proves the claim. Otherwise \(v\to j\) in \(G\). For any other \(i\in U\setminus\{j,v\}\), nonadjacency of \(i,j\) in \(G\) would give an unshielded noncollider at \(v\) in \(G\) and an unshielded collider there in \(G_0\). A separating set supplied by \(G\) would contain \(v\), contradicting faithfulness to \(G_0\). Hence \(j\) is adjacent to all others in \(U\), as needed. This is also a consequence of the transformational characterization of inclusion~\cite{chickering02}. Equivalent graphs have identical prices. A fitting graph outside the true class costs at least \(\gamma\) more, by Section~\ref{sec:score}.

\begin{theorem}[Finite-sample recovery by a penalized score]\label{th:finite}
Output the skeleton and unshielded colliders of any minimizer of
\(S_z(G)+\Pi(G)\) on \(\cG_k\). Suppose \(B<\Delta/2\) and put
\[
 R^2=\min\left\{\frac{\gamma}{b},\
          \frac{\Delta}{4a^2},\
          \frac{\Delta/2-B}{b}\right\}.
\]
If \(\|z-\theta\|_2<R\), the output describes precisely \(\cC(P)\). For any even \(q\ge2\), if \(\big\|\|z-\theta\|_2\big\|_{L_q}^2\le V_q\), then
\begin{equation}\label{eq:finite-risk}
 \prob_P\{\wh{\cC}\ne\cC(P)\}
   \le \min\{1,(V_q/R^2)^{q/2}\}.
\end{equation}
\end{theorem}
\begin{proof}
For fitting graphs outside the true class, the price increment exceeds the largest possible improvement \(be^2\). For a nonfitting graph the penalized score difference from the truth is at least
\(\Delta_G-a e\sqrt{\Delta_G}-be^2-B>\Delta_G/2-be^2-B>0\).
Use Markov's inequality for the probability statement.
\end{proof}

The dependence on the signal gap is linear in the required squared accuracy when the prices can be chosen on that scale. The bound also applies to an approximate optimizer with objective error at most \(\xi\), replacing \(\gamma\) by \(\gamma-\xi>0\) and \(B\) by \(B+\xi\). A heuristic search without such a certificate does not receive this guarantee.

\clearpage
\subsection{An explicit bound in terms of the reports}

For each \(U\), select a minimum cover and assign its coordinates to the covering tables by a deterministic tie rule. Group batches by the resulting \emph{partition of \(U\)}, irrespective of other releases. Discard uncovered batches for this target. A group \(g\) with \(s_g\) pieces has information \(I_g=\sum_{b\in g}m_b^{2-s_g}\). Keep groups with \(I_g\ge1\). Write \(I_U^+\) for their total and \(h_U\) for their number. There are at most \(\mathrm{Bell}(|U|)\) partitions, so
\[
 0\le I_n(U)-I_U^+\le\mathrm{Bell}(|U|),\qquad h_U\le\mathrm{Bell}(|U|).
\]
The bound does not count layouts on irrelevant coordinates. Within a group apply Proposition~\ref{prop:moment} to the product contrast on each piece. Pool group estimates with weights \(I_g/I_U^+\). Require \(I_U^+>0\) for every target.

\begin{proposition}[A computable moment bound]\label{prop:explicit}
Let \(A_{s,q}\) be the explicit constants in Appendix~\ref{app:constants} and
\(\bar A_{r,q}=\max_{1\le s\le r} A_{s,q}\). For the pooled estimates, either before projection or after exact Euclidean projection onto the set of locally valid contrast vectors, one may take
\begin{equation}\label{eq:V}
 V_q=\sum_{U\in\cF}
 \frac{n_U^2 h_U\bar A_{|U|,q}^2}{I_U^+}.
\end{equation}
For a single layout replace \(\bar A_{|U|,q}\) by \(A_{r(U),q}\).
\end{proposition}
\begin{proof}
A basis matrix scaled by \(1/\sqrt{b_i}\) is orthogonal. Removing its constant column leaves squared row norm \(1-1/b_i\), so each unscaled contrast has magnitude at most \(\sqrt{b_i-1}\). Divide each piece by the product of these bounds and restore the scale after estimation. For one coefficient the group error in \(L_q\) is at most \(\sqrt{n_U}A_{s_g,q}/\sqrt{I_g}\) by the appendix. Minkowski and \(\sum_g\sqrt{I_g}\le\sqrt{h_U I_U^+}\) bound the pooled error. Apply Minkowski in \(L_{q/2}\) to the sum of squared errors over coefficients. Euclidean projection onto a closed convex set containing the truth cannot increase its distance from the truth.
\end{proof}

\key{Using the bound.}
For a common layout write \(M_q=\sum_U n_U^2 A_{r(U),q}^2\). Then \(V_q\le M_q/T\). A sufficient design condition at error probability \(\alpha\) is \(T\ge1\) and
\[
                 T > M_q\,\alpha^{-2/q}/R^2.
\]
If the prices depend on \(T\), use \(R(T)\) in this inequality. For an explicit choice with a known lower gap \(\Delta_0\le\Delta\), use the common edge price \(\Delta_0/(4E)\), \(E=kd-k(k+1)/2\). It suffices that
\(T>4M_q\alpha^{-2/q}\max\{Eb,a^2\}/\Delta_0\).
The constants are conservative. They quantify how dimension, small cells, conditioning, signal, layout and confidence enter a sufficient bound. They are unsuitable for predicting the first successful finite trial. No dimension-uniform recovery claim follows.
\clearpage
\section{Computing the estimator}\label{sec:compute}

We separate three costs. The number of rows controls the precision of a directly reported frequency. The size of an active family controls reconstruction. The number of vertices considered together controls graph search. These costs can differ by orders of magnitude.

\subsection{Streaming a fixed query}

For a requested \(U\), intersect each available scope with \(U\). To find a minimum cover, start from the empty mask and add arcs \(V\to V\cup(S\cap U)\) of unit cost. At most \(2^{|U|}|\cS|\) arcs are inspected with word-size masks. Assign coordinates to a minimum cover in a deterministic order, dropping unrelated fields. Batches that induce identical pieces have the same estimator even if their other scopes differ. The layout can be indexed in advance. Accessing a large input still costs time, at least the cost of reading the relevant counts.

For one fixed split and one product of \(s\) bounded functions, store \(T_1,\ldots,T_s\) and
\begin{equation}\label{eq:stream}
 R_D=\sum_b m_b\prod_{i\in D}(C_{bi}/m_b-a_i),
 \qquad D\subseteq[s].
\end{equation}
The anchors \(a_i\) may be the first observed frequencies. Here \(R_\varnothing=T_1\) and \(\wh\mu_i=a_i+R_{\{i\}}/T_1\). Translation gives the exact identity, with \(j=|D|\),
\[
 \sum_b w_{bj}\prod_{i\in D}\wh Y_{bi}
   =\sum_{A\subseteq D}R_A\prod_{i\in D\setminus A}(a_i-\wh\mu_i).
\]
Subtract \(T_{j+1-|\pi|}\prod_{B\in\pi}\wh\kappa_B\) for each nonsingleton correction partition in~\eqref{eq:estimator}, then divide by \(T_j\). This reproduces the two-pass plug-in estimator in exact arithmetic. A single-pass implementation can use compensated summation. Rounding error is separate from the statistical bound.

\key{A third-order calculation.}
Take three singleton tables and signs. Write \(Z_{bi}=(C_{bi}-m_b\wh\mu_i)/\sqrt{m_b}\).
For \(s=3\) the complete calculation is
\begin{align*}
 \wh\kappa_{ij}&=J^{-1}\sum_b Z_{bi}Z_{bj},&
 \wh\kappa_{123}&=\frac{\sum_b m_b^{-1/2}Z_{b1}Z_{b2}Z_{b3}}{\sum_b m_b^{-1}},\\
 \wh\theta_{123}&=\wh\kappa_{123}+\wh\mu_1\wh\kappa_{23}
 +\wh\mu_2\wh\kappa_{13}+\wh\mu_3\wh\kappa_{12}
 +\wh\mu_1\wh\mu_2\wh\mu_3 .
\end{align*}
The cell \(+++\) has estimate \((1+\sum_i\wh\mu_i+\sum_{i<j}\wh\theta_{ij}+\wh\theta_{123})/8\), where \(\wh\theta_{ij}=\wh\kappa_{ij}+\wh\mu_i\wh\mu_j\). At order four, subtract \(T_3(\wh\kappa_{12}\wh\kappa_{34}+\wh\kappa_{13}\wh\kappa_{24}+\wh\kappa_{14}\wh\kappa_{23})\) from the weighted fourth product before dividing by \(T_4\).

\key{Cost.}
For one coefficient use \(O(2^s+s)\) arithmetic and storage per update by removing the lowest set bit in each subset product. Readout takes \(O(3^s+\sum_{j=1}^s\binom sj j\,\mathrm{Bell}(j))\) arithmetic with products cached. For all categories of blocks with \(c_i\) cells, a dense tensor version of~\eqref{eq:stream} has \(\prod_i(1+c_i)\) entries. Memory is independent of \(J\) in machine words. Exact bit lengths may grow. Exponential dependence on simultaneous order remains.

\clearpage
\subsection{Overlapping covers and legal probability tables}

\key{Repeated views of the same interaction.}
When \(AB,AC,BC\) are available, there are three ways to estimate \(\theta_{ABC}\). Pair the total for \(A\) with the total for \(BC\), or use either of the other two splits. For any pair of complementary blocks \(F,G\) the estimate is
\begin{equation}\label{eq:two}
 \wh\mu_F\wh\mu_G+
 \frac1J\sum_b\frac{(C_{bF}-m_b\wh\mu_F)(C_{bG}-m_b\wh\mu_G)}{m_b}.
\end{equation}
We average the three estimates. This also minimizes the sum of squared discrepancies from the three moment estimates with identity weights. Their errors are correlated. The information count remains \(J\), even if all three are used. Under a common layout a deterministic convex combination of minimum-split estimates satisfies the same \(L_q\) bound by Minkowski. In varying designs one can first form a complete pooled estimate for each deterministic tie rule and then average, using the largest resulting bound.

\key{Projection in shared coordinates.}
Let \(\cK\) be the set of coefficient vectors inducing nonnegative tables on all maximal requested scopes. The constant coefficient is fixed. It gives unit mass, and using each lower coefficient once forces all overlaps to agree. The closed convex set \(\cK\) contains \(\theta\). It may strictly contain the globally extendible vectors. For instance, three fair signs cannot be pairwise opposite almost surely. Nevertheless the three pairwise tables specifying this property agree on the singletons.

The Euclidean projection onto one block constraint is simple. For a maximal \(U\), convert its coefficients into \(p(x)=b_U^{-1}(1+\sum_{j}\phi_j(x)z_j)\), where the sum runs over the nonconstant products supported inside \(U\). Project onto the probability simplex by sorting~\cite{simplex}. Transform back and leave all other coordinates unchanged. Parseval proves this is the block projection. Dykstra's cyclic algorithm~\cite{dykstra} uses one correction vector per block. At a visit add the stored correction to the current block, project, retain the difference as the next correction and replace that block. Iterate to obtain the projection onto the intersection. One sweep with dense local transforms costs \(O(\sum_U b_U^2)\) arithmetic and \(O(\sum_U b_U)\) correction storage, summing over maximal scopes.

\key{A bounded exit.}
In the binary experiments we stop by 40 sweeps. With current tables \(p_U\), put \(l=\min(0,\min_{U,x} b_U p_U(x))\). Multiply every nonconstant coefficient by \((1-l)^{-1}\). The new cells satisfy
\(b_U p'_U(x)=1+(b_U p_U(x)-1)/(1-l)\ge0\).
The implementation leaves a small roundoff margin. This produces jointly consistent overlaps at the iteration cap. The exact projection bound in Proposition~\ref{prop:explicit} applies at convergence. For any feasible approximation \(z\), one can instead use the observed residual \(\|z-\wh\theta\|_2\) added to a confidence radius for the raw estimate. If the raw estimates are feasible the computation leaves them unchanged. At a fixed positive law the probability of needing any repair tends to zero.

\clearpage
\subsection{Penalized search with a compact output}

\infobox{\noindent\textbf{Algorithm 2. Streaming reconstruction and graph selection}\\[3pt]
\small
\textbf{Input.} Independent batches, predetermined scopes, finite alphabets and an indegree bound.\\[2pt]
\textbf{1.} For every requested \(U\), update the group accumulators in~\eqref{eq:stream}. Report unsupported targets if any \(I_U^+=0\). Pool as in Section~\ref{sec:finite}.\\[2pt]
\textbf{2.} Form shared coefficients, optionally averaging redundant splits. Project onto \(\cK\) and compute the local entropies \(H_z(U)\).\\[2pt]
\textbf{3.} For each candidate parent set \(A\) of vertex \(i\), tabulate
\[
 c_i(A)=H_z(A\cup\{i\})-H_z(A)+
             \sum_{\varnothing\ne V\subseteq A} w_{V\cup\{i\}} .
\]
\textbf{4.} Minimize the sum of local costs over acyclic assignments. Return the skeleton and unshielded colliders of one minimizer, with a fixed tie rule.}

\key{Prices used in the experiments.}
Let \(I_U=I_n(U)\) and \(T=\min_{U\in\cF} I_U\). For \(x>0\), put
\(f(x)=\log(1+x)/(2x)\) and \(g(x)=\log(1+\log(1+x))/(2x)\).
We use the following design-dependent choice for \(|U|\ge2\),
\begin{equation}\label{eq:mixed}
 w_U=\tfrac12\id\{|U|=2\}g(T)+n_U
 \begin{cases}
 f(I_U),&\text{if every contributing batch gives the contrast directly},\\
 g(I_U),&\text{otherwise}.
 \end{cases}
\end{equation}
A batch of one row is direct whenever it covers \(U\). The first term provides a minimum price for any additional edge. The second scales the charge for each group of \(n_U\) coefficients by its own information. The log-log choice for indirect contrasts was motivated by overpenalization in the pilot examples. It has no optimality claim. We also evaluate a common edge price \(g(T)\) alone and a nominal parameter penalty \(f(T)\sum_i 2^{|\Pa_G(i)|}\) in binary experiments. The latter uses \(T\) as a nominal sample size in a BIC-style comparison~\cite{bic}. It does not evaluate the aggregate likelihood.

\key{Consistency.}
For fixed dimension and \(T\to\infty\), prices in~\eqref{eq:mixed} satisfy \(B=o(1)\) and \(T\gamma\to\infty\). Proposition~\ref{prop:explicit} gives \(V_2=O(1/T)\). Thus Theorem~\ref{th:finite} proves consistency under exact search. Consistency also holds with the bounded exit above, since the raw tables are feasible with probability tending to one. The compact output specifies the entire equivalence class even when it contains exponentially many DAGs.

\key{Exact search.}
Let \(F_i(S)=\min_{A\subseteq S,\,|A|\le k}c_i(A)\). The last vertex in an ordering is a sink, so
\[
 D(\varnothing)=0,\qquad
 D(S)=\min_{i\in S}\{D(S\setminus\{i\})+F_i(S\setminus\{i\})\}.
\]
Backtracking gives a minimizer. The standard subset dynamic program~\cite{silander} takes \(O(d^2 2^d)\) time and \(O(d2^d)\) space including subset-minimum tables. Appendix~\ref{app:gaps} computes the best score outside the selected equivalence class and gives a stability check.
\clearpage
\subsection{How much can redundant covers buy?}\label{sec:var}

An exact calculation for~\eqref{eq:path} explains why pooling can reduce error although the reports reuse the same rows. For \(i=1,2,3\) put \(Z=X_1X_2X_3\), \(G_i=X_i\), \(F_i=ZX_i\), \(r_i=\EX F_i\) and \(f_i=F_i-r_i\). Then \(\EX G_i=0\) and \(\EX(F_iG_i)=\tau\). Let \(L_i\) be~\eqref{eq:two} for \(F_i,G_i\), using the empirical means even though the law is specified for the calculation. Set \(N=Jm\), \(a=1-(m-1)/N\) and define
\[
 K_{ij}=\EX(f_i f_j)\EX(G_i G_j)+\EX(f_i G_j)\EX(G_i f_j).
\]

\begin{proposition}[Finite covariance of redundant splits]\label{prop:var}
For fixed weights \(v_i\) summing to one, let \(L=\sum_i v_i L_i\). Then \(\EX L=a\tau\) and
\begin{align}
 \Var(L)&=\frac1N\Var\left(a Z+(1-a)\sum_i v_i r_i G_i\right)
          +\frac{(m-1)a^2+(N-m)(1-a)^2}{N}\ v^\top K v .
 \label{eq:poolvar}
\end{align}
In particular the first term alone remains when \(m=1\).
\end{proposition}
\begin{proof}
Index all rows by \(u,w\), and write \(u\sim w\) when they belong to the same batch. Expansion of the empirical means gives
\[
 L_i=r_i\bar G_i+\sum_{u,w=1}^N M_{uw}f_{iu}G_{iw},
 \qquad M_{uw}=\frac1N\left(\id\{u\sim w\}-\frac{m-1}{N}\right),
\]
where \(\bar G_i\) is the overall sample mean. Each diagonal coefficient equals \(a/N\). The diagonal terms together with \(r_i\bar G_i\) give the sample mean of \(a Z+(1-a)r_i G_i\). Each off-diagonal term has zero expectation. Its conditional mean given either of its rows is zero as well, so it is uncorrelated with every one-row term.

Two off-diagonal terms can contribute to the covariance only for identical ordered row pairs or reversals. These two cases give the two summands in \(K_{ij}\), since \(M\) is symmetric. Each row has \(m-1\) off-diagonal entries equal to \(a/N\) and \(N-m\) equal to \(-(1-a)/N\). Summing their squares over all rows yields~\eqref{eq:poolvar}.
\end{proof}

\key{A restricted finite-sample guarantee.}
At \(m=16,J=512\), a single \(AB,C\) split has variance \(0.001493\) for the path and \(0.001519\) for the triangle. Equal weighting gives \(0.000769\) and \(0.000777\). The correlations prevent a threefold reduction. In the two-law problem, decide for the triangle if \(L>a/16\). Cantelli's inequality bounds either error by
\(\Var(L)/(\Var(L)+(a/16)^2)\), below \(0.167\) for the pooled rule at these sizes. This test assumes the two specified alternatives. The guarantee in Theorem~\ref{th:finite} concerns unrestricted selection within the bounded-indegree class.

The variance calculation uses only independence of the rows and the displayed moment identities. The replication code verifies both moments by enumerating count distributions for five small designs, five choices of weights and both laws, with rational arithmetic.
\clearpage
\begingroup\linespread{1.05}\selectfont
\section{Finite-sample checks}\label{sec:evidence}

\subsection{Exact count distributions and optimal testing}

A recovery failure can reflect either a loss of information or the behavior of a particular algorithm. To separate these effects we first compute the distributions of the reports for two known hypotheses, before estimating any graph. Start with one atom at the zero vector and, for each new row, add its feature vector \(Z\) to each existing count vector and accumulate the corresponding mass. We use integer weights and merge identical sums exactly. For~\eqref{eq:path} the weights in lexicographic sign order, with minus first, are
\[
 64P_0=(18,6,2,6,6,2,6,18),\qquad 64P_{1/8}=(17,7,3,5,7,1,5,19).
\]
With equal prior probabilities, the optimal one-batch testing error is \((1-\TV)/2\). The two hypotheses in each comparison are fixed and known to the optimal test.

\begin{figure}[htbp]
\centering\includegraphics[width=\linewidth]{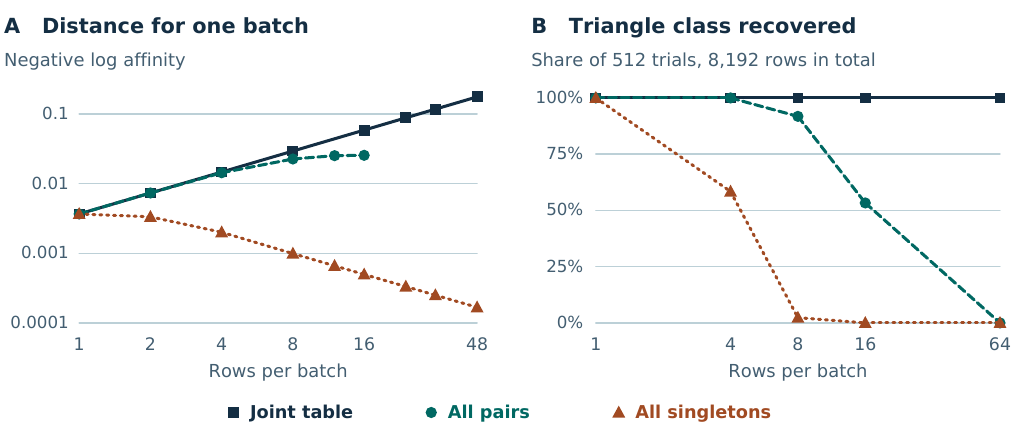}
\caption{Left, the Bhattacharyya distance for~\eqref{eq:path}, on log scales. The full table gives a linear law exactly. The other lines connect enumerated points. Right, exact equivalence class recovery by Algorithm 1 under the triangle, at fixed total sample size. Coincident symbols overlap. A small distance between two known alternatives and errors from a multicandidate score threshold are different phenomena.}
\label{fig:counts}
\end{figure}

\begin{table}[htbp]
\centering\tabstyle
\caption{Distance \(D_m=\bD(P^{[m]},Q^{[m]})\) and equal-prior error for a single release. For the four-variable pair see Appendix~\ref{app:four}. The normalization is prescribed by Theorem~\ref{th:distance}.}
\begin{tabular*}{.98\linewidth}{@{\extracolsep{\fill}}lrrrrr@{}}
\toprule
Reported scopes & \(\ell\) & \(m\) & Count vectors & \(m^{\ell-2}D_m\) & Error\\
\midrule
All pairs, \(d=3\) &2&4&329&0.014315&0.435883\\
                    &2&8&6,105&0.022575&0.417561\\
                    &2&16&194,769&0.025485&0.417039\\
All singletons, \(d=3\) &3&8&729&0.007919&0.486422\\
                  &3&16&4,913&0.007951&0.490727\\
                  &3&48&117,649&0.008040&0.494772\\
All singletons, \(d=4\) &4&4&625&0.001358&0.496952\\
                  &4&8&6,561&0.001167&0.498698\\
                  &4&16&83,521&0.001087&0.499372\\
\bottomrule
\end{tabular*}
\end{table}

At \(\ell=3\), giving the observer more rows in a single batch can bring optimal error \emph{closer} to one half. At \(\ell=2\), the theorem permits finite-sample error to move in either direction. The fluctuation signal survives but one draw of it cannot give consistency. The displayed square roots and logarithms are numerical evaluations of integer count laws. The proofs establish the rates without fitting slopes to the displayed points.

\clearpage
\endgroup
\subsection{Three regimes at the same batch size}\label{sec:regimes}

Fix the path and triangle in~\eqref{eq:path} with equal prior probabilities and release only the three singleton counts from each batch. Here \(\ell=3\). Compare \(J=1\), \(J=m\) and \(J=m^2\) batches, so \(T_3\) tends to zero, stays at one or diverges. We evaluate the optimal test before turning to Algorithm 1.

\begin{table}[htbp]
\centering\tabstyle
\caption{Affinity of the full release and optimal equal-prior testing error. Affinities are rounded from certified intervals. For \(J=1\) the error is computed by integer summation. The other two error columns are Monte Carlo integrals. The limits follow from Theorem~\ref{th:critical}.}
\begin{tabular*}{.99\linewidth}{@{\extracolsep{\fill}}lrrrrrr@{}}
\toprule
&\multicolumn{2}{c}{\(J=1\)}&\multicolumn{2}{c}{\(J=m\)}&\multicolumn{2}{c}{\(J=m^2\)}\\
\cmidrule(lr){2-3}\cmidrule(lr){4-5}\cmidrule(l){6-7}
\(m\)&Affinity&Error&Affinity&Error&Affinity&Error\\
\midrule
4 &0.997999&0.4789&0.992020&0.4539&0.968460&0.4033\\
8 &0.999011&0.4864&0.992113&0.4537&0.938615&0.3626\\
16&0.999503&0.4907&0.992081&0.4530&0.880548&0.3077\\
24&0.999667&0.4925&0.992042&0.4518&0.825514&0.2702\\
32&0.999750&0.4936&0.992019&0.4520&0.773811&0.2377\\
48&0.999833&0.4948&0.991992&0.4513&0.679826&0.1919\\
\midrule
Limit&1&0.5000&\(e^{-7/864}\)&0.4494&0&0.0000\\
\bottomrule
\end{tabular*}
\label{tab:critical}
\end{table}

\key{Calculation.}
For each possible one-batch report let \(u,v\) be its integer weights under the two hypotheses, each with denominator \(64^m\). Bound \(\sqrt{uv}\) above and below by consecutive multiples of \(10^{-22}\) using an integer square root. Sum, divide by the denominator and round outwards before raising both endpoints to the power \(J\). The two endpoints agree after rounding to twelve decimal places. For \(J>1\), draw 32,768 independent report sequences under the path from the enumerated law. For each sequence compute the log likelihood ratio \(L\) of the triangle against the path. Integrate \(\min(1,e^L)/2\) by averaging. Its expectation under the path is exactly the optimal error. Estimated standard errors are at most \(0.00035\) for \(J=m\) and \(0.00104\) for \(J=m^2\).

\key{Interpretation.}
At \(J=m\), increasing the total sample size from \(16\) to \(2{,}304\) has little effect. The limiting error remains \(0.44935\ldots\). At \(J=m^2\), the same increase in batch size leads to vanishing error in the limit, although the estimated error at \(m=48\) still exceeds \(0.19\). Releasing identical copies of the \emph{same} batch would preserve the \(J=1\) column, since the reports and their copies determine one another. Only independent batches justify the powers of the affinity.

\key{A separate check on the exponent.}
For one batch in this example, Appendix~\ref{app:critical} gives \(m D_m\to7/864\approx0.008102\), close to the value \(0.008040\) at \(m=48\). Appendix~\ref{app:four} provides a finite combinatorial identity for a different family of sign distributions. Both calculations are independent of the graph estimator.

\clearpage
\subsection{Equivalence class recovery}

We simulated 512 independent trials for each law in~\eqref{eq:path} and each design. The three release formats within a trial share the same rows. The simulator generates the histogram for each batch, then passes just the allowed sums of sign products to Algorithm 1. This is equivalent to passing binary tables. For a target moment we use the first minimum cover in increasing integer-mask order, assigning overlaps to the first covering piece. We enumerate all 25 labeled three-node DAGs. A trial succeeds only if the \emph{entire} returned set equals the true class (three DAGs for the path, six for the triangle). Invalid tables count as failures. The numerical tolerance for negative roundoff is \(10^{-12}\).

\begin{table}[htbp]
\centering\tabstyle
\caption{Correct recoveries out of 512, displayed as path / triangle. The last column gives failures due to invalid cells for singleton releases, already counted as errors. The top six rows each use 8,192 observations. In the last three rows the batch size stays at eight.}
\begin{tabular*}{\linewidth}{@{\extracolsep{\fill}}lrrcccc@{}}
\toprule
Size & \(J\) & \(T_3\) & Joint & All pairs & Singletons & Invalid\\
\midrule
1 &8,192&8,192&511 / 512&511 / 512&511 / 512&0 / 0\\
4 &2,048&512&512 / 512&512 / 512&502 / 299&0 / 9\\
8 &1,024&128&512 / 512&511 / 470&103 / 12&11 / 72\\
16 &512&32&511 / 512&512 / 273&0 / 0&129 / 190\\
64 &128&2&511 / 512&1 / 0&0 / 0&374 / 381\\
1 and 15 &1,024&546.13&512 / 512&511 / 466&508 / 335&0 / 2\\
\midrule
8&2,048&256&512 / 512&512 / 511&475 / 140&1 / 28\\
8&8,192&1,024&511 / 512&512 / 512&501 / 436&0 / 0\\
8&32,768&4,096&512 / 512&512 / 512&502 / 512&0 / 0\\
\bottomrule
\end{tabular*}
\label{tab:recovery}
\end{table}

For pair releases, the only invalid counts (path / triangle) were \(0/1\) at size 16 and \(1/33\) at size 64. No direct joint release was invalid. All three designs can still err with valid tables.

\key{A failure with exact probabilities.}
For all pairs at \(J=128\), \(\lambda_{128}=0.03797\). Even with the population tables the triangle's score advantage over the path is just \(I(A;C\mid B)=0.01428\) nats, so a two-edge graph survives the tolerance. For the true path, the collider's excess score is \(I(A;C)=0.03158\) nats. The tolerance admits an extra equivalence class. Thus the poor results at this setting would persist even if estimation noise were removed from the scores. The asymptotic tolerance was used unchanged throughout. A single recovery proportion in Table~\ref{tab:recovery} has standard error at most \(1/(2\sqrt{512})\approx 0.0221\).

\key{A test beyond the constructed pair.}
We drew 80 graphs uniformly with replacement from all 443 four-vertex DAGs of indegree at most two. Each binary conditional probability was drawn independently from \([0.1,0.9]\) with uniform density. No graph was discarded for having weak edges. For each graph and schedule we used twelve independent samples of 8,192 rows. Correct-class frequencies for the direct three-way release, all pairs and all singleton tables were, respectively, \(45.31\%,12.81\%,1.25\%\) at batch size eight and \(45.73\%,1.88\%,0.00\%\) at size 32. The corresponding standard errors across independent networks were \(5.1,3.3,1.0\) and \(5.2,1.1,0.0\) percentage points. The last zero denotes zero observed successes. At size 32, \(81.4\%\) of the singleton runs produced an invalid table.

Even direct tables leave weak edges unresolved. Evaluating the same tolerance on exact population scores at \(T=8{,}192\) recovers only 35 of the 80 classes. This experiment illustrates why the consistency statement has no uniform finite-sample interpretation. The small graph search and the numerical tolerance are explicit choices. They are not recommended defaults for large networks.
\clearpage
\subsection{Which changes improve selection?}\label{sec:paired}

We replayed the identical simulated releases behind Table~\ref{tab:recovery} and the four-variable study. The implementation verifies the baseline counts trial-group by trial-group. To isolate changes we report six rules. \emph{Raw} is Algorithm 1. \emph{Proj} changes only the probability repair. \emph{Edge} uses the projected tables and the common edge price \(g(T)\). \emph{BIC} uses the nominal parameter price in Section~\ref{sec:compute}. \emph{Design} uses~\eqref{eq:mixed} on one split. \emph{Pool} adds averaging over all minimum two-piece splits. The latter four select one minimizer and compare its entire equivalence class with truth. Enumeration here allows independent verification of the optimized score. These comparisons are exploratory. We use new draws in Section~\ref{sec:strength}.

\begin{table}[htbp]
\centering\tabstyle
\caption{Exact class recovery in percent over 512 trials per row, with 8,192 observations. P and T denote the path and triangle. The last column is a 95\% Wilson interval for Pool.}
\begin{tabular*}{\linewidth}{@{\extracolsep{\fill}}rllrrrrrrr@{}}
\toprule
\(m\)&Release&Law&Raw&Proj&Edge&BIC&Design&Pool&Interval\\
\midrule
\RowsThree
\bottomrule
\end{tabular*}
\label{tab:three}
\end{table}

\key{A price can solve one problem and create another.}
For pairs and \(m=16\), changing only the price after projection raises triangle recovery from \(53.5\%\) to \(98.8\%\) under Edge, while path recovery falls to \(76.2\%\). Using all three covariance estimates with the design price instead gives \(99.6\%\) and \(97.9\%\), respectively. The different estimators use the same released information. They differ in how they combine it and in the evidence required for an extra arrow.

\key{A population check.}
For \(J=128\), \(m=64\) and pair releases, the extra cost of the triangle over the path in~\eqref{eq:mixed} is \(f(8192)+1.5g(128)\), about \(0.0109\) nats. This is smaller than the triangle's score advantage. Evaluating all 25 graphs with the true tables recovers both classes, repairing the population failure of Algorithm 1. The advantage over a two-edge graph is still small on the scale of sample fluctuations. Only \(62.7\%\) of the triangle trials succeed.

\key{The cost of losing correspondence.}
With \(m=64\) the singleton design has \(T_3=2\). All projected trials now have legal tables, but just one out of 512 triangles is recovered by Pool. In this case even its population version selects the wrong class. A feasible table is a prerequisite for entropy scoring. It is not evidence that the high-order interaction is well measured.

\clearpage
\subsection{Random networks and signal dependence}\label{sec:strength}

\begin{table}[htbp]
\centering\tabstyle
\caption{Four-variable experiment. Rates in percent average 12 replicates per network, then 80 independent networks. Bad is the raw invalid-table rate. The final column gives approximate 95\% intervals for the paired improvement of Pool over Raw in percentage points, using the network as the sampling unit. The last schedule alternates sizes one and fifteen.}
\begin{tabular*}{\linewidth}{@{\extracolsep{\fill}}llrrrrrrr@{}}
\toprule
Size & Release & Bad & Raw & Proj & BIC & Design & Pool & Paired change\\
\midrule
\RowsFour
\bottomrule
\end{tabular*}
\label{tab:four}
\end{table}

At size 32, the gain from projection alone on pairs is \(0.2\) percentage points. Repricing and averaging the estimates raises the recovery rate to \(41.0\%\). For directly observed triples the nominal parameter penalty slightly outperforms Pool. The networks with weak edges remain in every comparison. The intervals in Table~\ref{tab:four} use the standard deviation of the 80 paired fractions divided by \(\sqrt{80}\), with multiplier \(1.96\). They describe Monte Carlo uncertainty within this design.

\begin{figure}[htbp]
\centering\includegraphics[width=\linewidth]{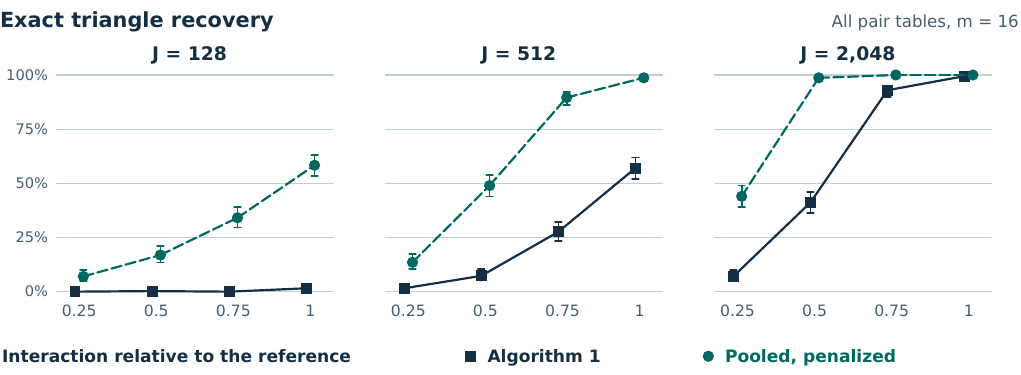}
\caption{Independent signal sweep. The abscissa is \(8\tau\) in~\eqref{eq:path}. Vertical bars give 95\% Wilson intervals over 384 trials. Markers at the same strength are offset slightly.}
\label{fig:signals}
\end{figure}

From left to right, the four population gaps in Figure~\ref{fig:signals} are \(0.00087\), \(0.00349\), \(0.00793\) and \(0.01428\) nats. At \(J=2{,}048\) the pooled rule recovers \(169/384\) of the weakest triangles and \(384/384\) of the strongest. The path endpoint is a different target. At that endpoint the corresponding count is \(378/384\).

\key{Magnitude of the sufficient bound.}
For the path and pair releases, \(\eta=1/32\), \(\sigma=1/4\) and \(\Delta=0.03158\). With \(q=2\), \(\alpha=0.05\), and the gap-based edge price from Section~\ref{sec:finite}, the sufficient bound is about \(3.32\cdot10^{10}\) batches. This loose guarantee uses worst-case moment and curvature bounds. It concerns a different price rule from Figure~\ref{fig:signals} and provides no practical estimate of the transition point.

\clearpage
\subsection{Effective information and estimation error}\label{sec:empiricalrisk}

For four signs take \(P(x)=(1+0.35\prod_i x_i)/16\). The target is the all-positive cell of mass \(1.35/16\). Partition the four variables into \(r\) disjoint scopes of sizes \(5-r,1,\ldots,1\). Each scope reports the count in its all-positive cell. Apply the estimator to those \(r\) indicators with unknown means. This experiment isolates estimation error without imposing faithfulness.

\begin{figure}[htbp]
\centering\includegraphics[width=\linewidth]{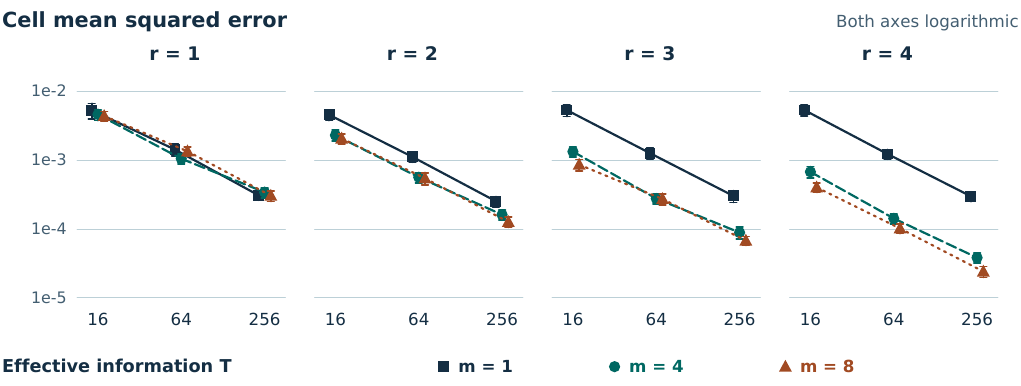}
\caption{Unprojected cell MSE against \(T_r=Jm^{2-r}\). Each point averages 256 independent replicates. Bars show \(1.96\) Monte Carlo standard errors on either side of the estimate. Small horizontal offsets separate markers at identical \(T_r\).}
\label{fig:rates}
\end{figure}

For example, at \(r=4,m=8\) the products \(T_r\cdot\mathrm{MSE}\) are \(0.00649,0.00656,0.00619\) at \(T_r=16,64,256\). A slope near \(-1\) on logarithmic axes agrees with the rate in Theorem~\ref{th:risk}. The constants differ across designs, especially when comparing batches of one with larger batches. Information at lower orders can differ even when \(T_r\) agrees. The file \texttt{rates.csv} includes unequal sizes and the corresponding errors.

\key{A likelihood benchmark with two signs.}
Take \(P_\tau(x,y)=(1+\tau xy)/4\) and release only the two singleton counts \(K,L\) in each batch. Marginal means are known in this submodel. Given \(K=k\), \(L\) is the sum of independent binomials with parameters \((k,(1+\tau)/2)\) and \((m-k,(1-\tau)/2)\). We maximize the exact count likelihood on 981 equally spaced values in \([-0.98,0.98]\). The known-mean moment estimate averages \((2K-m)(2L-m)/m\). The plug-in version uses~\eqref{eq:two} with estimated means.

\begin{table}[htbp]
\centering\tabstyle
\caption{Mean squared error for \(\tau\), multiplied by \(10^3\), at \(m=8\). Entries give means and Monte Carlo standard errors over 512 trials.}
\begin{tabular*}{\linewidth}{@{\extracolsep{\fill}}rrccc@{}}
\toprule
\(J\)&\(\tau\)&Plug-in&Known means&Grid likelihood\\
\midrule
\RowsExact
\bottomrule
\end{tabular*}
\label{tab:ml}
\end{table}

The likelihood uses the one-parameter family, including its fixed marginal laws. Its improvement at \(\tau=0.6\) illustrates the efficiency that a general moment estimator can leave unused. Near zero the three errors are similar.

\clearpage
\subsection{Changing scopes and heterogeneous populations}\label{sec:heterogeneity}

Take independent uniform causes with three and four categories and a five-category effect. For each of the 12 parental assignments, normalize five independent unit exponentials shifted by \(0.14\). Fix this conditional table for the entire experiment. Batch sizes alternate between two and ten. In the rotating design the released pair changes after every two batches and the remaining variable is reported separately. Thus all three two-piece splits occur equally often. No three-way table is released in that design.

\begin{table}[htbp]
\centering\tabstyle
\caption{A \(3\times4\times5\) alphabet. Bad is the percent of raw tables with a negative cell. Cell MSE averages all 60 cells and is multiplied by \(10^6\). Uncertainty is one standard error over 64 replicates. Hits count exact recovery of the collider class.}
\begin{tabular*}{\linewidth}{@{\extracolsep{\fill}}rlrrccr@{}}
\toprule
\(J\)&Release&\(I_n(ABC)\)&Bad&Raw MSE&Repaired MSE&Hits\\
\midrule
\RowsMixed
\bottomrule
\end{tabular*}
\label{tab:cat}
\end{table}

Here we reconstruct a whole three-way table by pooling its split estimates. For this demonstration, projection uses nonnegativity and the observed singleton margins. Dykstra iterations alternate between the orthant and the affine constraints. A final step towards the product of those margins enforces feasibility after at most 64 sweeps. We derive all scores from this one table, with prices~\eqref{eq:mixed}. These affine constraints use noisy sample margins, so the exact nonexpansion statement about a set containing the truth need not hold. Cell MSE and exact class recovery rank designs differently. In particular the rotating design's class frequency does not improve monotonically in this small study.

\key{A counterexample to pooling changing populations.}
Suppose batches have a random row law \(P_b\), with rows independent given that law. For functions \(F,G\) and common size \(m\), total covariance gives
\[
 \Cov(C_F,C_G)=m\EX\Cov_{P_b}(F,G)
        +m^2\Cov\big(\EX_{P_b}F,\EX_{P_b}G\big).
\]
For conditionally independent Bernoulli coordinates with both means \(0.5\pm0.12\) chosen by one fair sign per batch, the within-batch covariance is zero. The pooled row covariance is \(0.0144\). Dividing count covariance by \(m\) instead gives \(0.0144m\). In 512 replications of \(J=512\), the mean centered estimates for \(m=1,4,16,64\) were \(0.0150,0.0573,0.2311,0.9188\). Even a projection to valid probabilities cannot recover the lost distinction.

\key{Perturbed sums.}
Add independent-of-data mean-zero errors to the two totals. Their cross-covariance divided by \(m\) adds to the target of the covariance estimator. In \texttt{perturb.csv} we use either two independent signs or one shared sign, so the bias contribution before empirical centering is zero or \(1/m\). These signed perturbations can exceed legal count ranges. They diagnose sensitivity and do not implement a privacy mechanism.

\clearpage
\subsection{Graph search at increasing dimension}\label{sec:scaling}

We sampled a hidden order uniformly and generated 16 independent networks for each \((d,k)\). The vertex at position \(k+1\) has \(k\) parents. Every other noninitial vertex has one parent, plus a second with probability \(0.35\) when possible, subject to \(k\). Parent identities are uniform among predecessors. Conditional success probabilities are independent uniform draws on \([0.09,0.91]\). We used all 4,096 rows of each network, including those generated by weak dependencies. The estimator receives the character coefficients of all marginal tables of sizes through \(k+1\) in one batch.

\key{Three optimizers.}
The exact solver is the subset recursion in Section~\ref{sec:compute}. Its truncated version keeps at most 32 distinct prefixes at each cardinality, merging equal variable sets by minimum score. Rank prefixes by improvement over the empty-parent costs on their own variables. Future candidate costs depend only on the predecessor set. Discarding a set can lose the optimum. The known-order benchmark receives the generating order and independently minimizes each legal family cost. All three use~\eqref{eq:mixed}.

\begin{table}[htbp]
\centering\tabstyle
\caption{Direct family tables. Median preparation and search times are in milliseconds. Hits and Order give exact class recoveries out of 16 for the named solver and the known-order benchmark. Agree counts equal equivalence classes for beam and exact search. A dash means exact search was omitted.}
\begin{tabular*}{\linewidth}{@{\extracolsep{\fill}}rrrrlrrrrr@{}}
\toprule
\(d\)&\(k\)&Moments&Families&Solver&Prep&Search&Hits&Order&Agree\\
\midrule
\RowsScale
\bottomrule
\end{tabular*}
\label{tab:scale}
\end{table}

The two size columns count \(\sum_{j=1}^{k+1}\binom dj\) nonconstant sign moments and \(d\sum_{j=0}^k\binom{d-1}j\) local costs. With \(d=20,k=4\), these counts are \(21{,}699\) and \(100{,}720\). Preparation includes computing entropies and prices, excluding simulation and encoding of reports. Measurements use Python 3.12 and NumPy 2.3.5 on an Intel Core i9-13900HX with one numerical thread. The design measures moderate finite problems. A change in the optimizer at \(d=20\) precludes attributing the accuracy difference to sample size alone.

For a beam of width \(W\) and at most \(F\) parent sets per vertex, scanning sorted family lists costs at most \(O(Wd^2 F)\) family checks after sorting. Copying an entire parent vector for a child prefix adds \(O(Wd^3)\) word operations to this implementation. Working storage for expanded prefixes is \(O(Wd^2)\) words beyond the score tables. Knowing an order reduces the search to \(O(dF)\) checks.

\clearpage
\subsection{Many simultaneous pair tables}\label{sec:wide}

To measure the combined cost of estimation and search, we generated 24 further networks for each of \(d=8,20\), now with \(k=2\) and 8,192 rows per network. The direct comparator observes all required tables. The other designs report only pair tables from batches of size 8 or 32. We use exact search at \(d=8\) and a beam of width 32 at \(d=20\). Neither solver sees the generating order.

\key{An exact conditional repair.}
Every lower contrast on a triple is directly observed. Write its cells as \((a_x+s_x t)/8\), with missing sign moment \(t\), known \(a_x\) and \(s_x=\pm1\). Nonnegativity is the interval
\[
  \max_{x:s_x=1}(-a_x)\le t\le \min_{x:s_x=-1}a_x.
\]
It is nonempty because the hidden empirical joint table is feasible. Project the average of the three estimates in~\eqref{eq:two} onto this interval. Different triples have independent constraints conditional on the measured coefficients. This gives the exact Euclidean projection with the lower moments fixed. It contracts error relative to the unreleased empirical table. The true population table may have different lower moments.

\key{A variance-sensitive comparison.}
For each of the three complementary splits let \(Z_F=C_F-m\wh\mu_F\). For each batch average
\((Z_FZ_G+\wh\mu_G Z_F+\wh\mu_F Z_G)/m\) over splits and take the sample variance \(v\) of those batch averages. This uses the first-order influence of the two estimated means. Let \(q_x\) be the cells at the midpoint of the feasible interval, \(N=Jm\), and set
\(h=\sum_x 1/\max(q_x,1/N)\,/64\).
This approximates the entropy curvature in \(t\). We leave edge prices unchanged and replace the triple price by \(\max(g(J),vh f(J))\). This exploratory rule has no calibration guarantee. The deterministic comparison in Theorem~\ref{th:finite} uses the realized prices. No unconditional risk bound for this tuning is asserted.

\begin{table}[htbp]
\centering\tabstyle
\caption{Paired networks. Bad counts the mean number of infeasible triples before conditional repair. TP, FP and FN are counts of recovered, added and missed skeleton edges, with one standard error over networks. Hits require every adjacency and unshielded collider to be correct.}
\begin{tabular*}{\linewidth}{@{\extracolsep{\fill}}rrlrcccr@{}}
\toprule
\(d\)&\(m\)&Rule&Bad&TP&FP&FN&Hits\\
\midrule
\RowsWide
\bottomrule
\end{tabular*}
\label{tab:wide}
\end{table}

For 20 variables and size 32, variance pricing reduces extra edges by about 4.8 per network at a cost of 0.63 more missed edges. None of the 24 pair-only trials at either size recovers the full class. Even direct reports give two successes. A high proportion of correct edges can coexist with poor exact recovery.
\clearpage
\section{Relation to prior work and limitations}\label{sec:related}

\key{Structure learning under partial observation.}
The scoring and equivalence arguments use classical results on DAGs~\cite{covered,chickering02}. Ben-David and Sabato~\cite{bendavid} evaluate bounded-indegree families by observing up to \(k+1\) coordinates of a fresh sample, with a near-optimal score as the target. For that observation model the pair in Lemma~\ref{lem:witness} gives identical transcripts if each fresh row reveals at most \(k\) coordinates, even with adaptive choices based on past rows. In our experiment every table in a batch shares the same rows. The marginal population probabilities can agree even when the joint law of their empirical counts differs.

Wien\"obst and Li\'skiewicz~\cite{wienobst} and Kocaoglu~\cite{kocaoglu} study causal information retained by low-order conditional independences. Section~\ref{sec:design} gives a separation between those Boolean statements and numerical tables. Work on integrating overlapping studies~\cite{tsam,janzing} asks which constraints or unobserved joint statistics can be inferred from different data sources. In a related testing problem, Daskalakis and Pan~\cite{dp} bound squared Hellinger distance between row laws factoring on a common DAG by distances on node families. Our Theorem~\ref{th:distance} compares the laws of the reports for arbitrary strictly positive row distributions.

\key{Aggregate and unpaired observations.}
Collective graphical models describe aggregate contingency counts~\cite{sheldon}. Liu, Sheldon and Dietterich~\cite{liu} derive their Gaussian approximation. Bernstein and Sheldon~\cite{bernstein} use second moments of aggregate data to estimate Markov transitions. The covariance identity underlying~\eqref{eq:uv} is part of this established methodology.

For two disjoint scopes our reports are precisely the two unordered samples in a broken-sample experiment on finite alphabets. Paslev and Huleihel~\cite{paslev} and Jiao, Wu and Xu~\cite{jiao} study dependence detection after correspondence is lost. Beier et al.~\cite{beier} infer joint laws from independent batches of unpaired points. Theorem 1.9 of Bi, Schmitzer and Stier~\cite{bi} gives a parametric concentration bound uniform over sufficiently large batch sizes under its regularity assumptions. Related supervised settings include label proportions~\cite{llp} and learning with a known correspondence graph~\cite{chen}. Two disjoint views cover every target in at most two steps, so they cannot exhibit the regimes \(J/m\) and \(J/m^2\). For three or more views, two laws may agree on \emph{every} union of two scopes. Theorem~\ref{th:distance} treats arbitrary overlaps and gives a two-sided distance bound that is uniform even as the competing laws approach one another.

\key{Convolution powers and information loss.}
The scale \(m^{2-\ell}\) has precedents. Lloyd~\cite{lloyd} studies Fisher information in a sample mean via cumulant expansions. Corollary 1.2 of Bobkov, Chistyakov and G\"otze~\cite{entropy} gives this power in entropic convergence to a Gaussian under moment matching and regularity conditions. Gavalakis and Kontoyiannis~\cite{discrete} give a discrete entropic central limit theorem. Duval~\cite{duval} studies loss of estimability from long compound Poisson increments. Here the comparison is directly between two finite-lattice count laws. Section~\ref{sec:smoothing} obtains the required upper bound from binomial orthogonality and a common component in the row laws. Appendix~\ref{app:fourier} uses classical local limit methods~\cite{lawler} to obtain the testing constant.

\key{Limits.}
We assume fixed dimension, fixed alphabets and predetermined scopes. The counterexamples in Section~\ref{sec:heterogeneity} show why dependent rows and noisy releases require their own observation model. The theorems do not cover adaptive layouts or growing dimension. Restricting the search to a small visible neighborhood can leave a hidden common cause. In that case the resulting graph need not have the causal meaning assumed in Theorem~\ref{th:main}. Appendix~\ref{sec:latent} addresses only compatibility with a fixed list.

\key{Conclusion.}
The coverage calculation measures information retained by the release. The score gap measures the information required by a graph comparison. Pooling, projection and search affect how much of the available information an estimator uses. They cannot overcome an absent joint cover or guarantee a large score gap.
\clearpage
\appendix
\section{Exact benchmarks and reproducibility}\label{app:four}

\subsection{An independent calculation for singleton reports}

Take the parity family
\(P_\theta(x)=2^{-d}(1+\theta\prod_i x_i)\), \(|\theta|<1\), and release all singleton tables. This family tests the statistical distance calculation without invoking a DAG. Write \(P_{\rm u}\) for the uniform law. With the convention \(\chi^2(p\Vert q)=\sum_x(p(x)-q(x))^2/q(x)\), the identity is
\begin{equation}\label{eq:chi}
 \chi^2(P_\theta^{[m]}\Vert P_{\rm u}^{[m]})
       =\sum_{a=1}^m \theta^{2a}\binom ma^{2-d}.
\end{equation}

\begin{proof}
Under the uniform law let \(V_i\) be the number of positive signs in column \(i\). For any fixed subset of \(a\) rows define \(K_a(V_i)\) as the conditional expectation of the product of those \(a\) signs given \(V_i\). As in Lemma~\ref{lem:bin} it is an average of distinct sign products. Consequently
\(\EX[K_a(V_i)K_b(V_i)]=\id\{a=b\}/\binom ma\).
The full likelihood ratio is \(\prod_{j=1}^m(1+\theta\prod_i X_{ji})\). Conditioning on all column counts gives the aggregate likelihood ratio. Expanding by row subsets and using conditional independence of columns under the reference law gives
\[
  \sum_{a=0}^m\theta^a\binom ma\prod_{i=1}^d K_a(V_i).
\]
Subtract the constant one, square, and apply orthogonality and independence to obtain~\eqref{eq:chi}.
\end{proof}

For \(d=2\) the right-hand side is a bounded geometric sum. For fixed \(d>2\) and fixed \(0<|\theta|<1\) it is asymptotic to \(\theta^2m^{2-d}\). The terms \(2\le a\le m/2\) are bounded in sum by \(O(m^{4-2d})\) using \(\binom ma\ge\binom m2\), and the rest have an exponentially small bound. This provides a direct check on the power of \(m\) in the upper bound. The family with \(d>2\) has pairwise independence and is not the faithful witness of Lemma~\ref{lem:witness}.

\subsection{Four-variable witness and audit protocol}

The four-variable example in Section~\ref{sec:evidence} uses bit positions \(0,1,2,3\) for the two endpoints at positions \(0,3\) and their common parents at \(1,2\). For bits \(a,c\) at the endpoints and integer \(j=x_1+2x_2\), let
\[
 w_j=12+((13j+7j^2)\bmod 29),\quad
 u_j=5+((7j+4j^2)\bmod 13),\quad
 v_j=6+((5j+7j^2)\bmod 11).
\]
The first integer mass is \(w_j u_j^a(23-u_j)^{1-a} v_j^c(23-v_j)^{1-c}\).
For the second, add the signed quantity \((-1)^{a+c+x_1+x_2}\lfloor 2w_{\min}/3\rfloor\), where \(w_{\min}\) is the smallest of the sixteen first masses. Normalize both by 57,132. Testing every binary conditional \(2\times2\) minor verifies that only the endpoint independence given both parents remains in the first model and no elementary independence remains in the second.

The script \texttt{audit.py} performs these checks with integers, verifies~\eqref{eq:kraw}, \eqref{eq:uv} and~\eqref{eq:chi} on finite ranges, and enumerates 114 maximal-scope families covering four coordinates. Across 1,254 choices of a family and a target of size at least two, it compares the cover size with the first differing moment found by multiplying row indicators.

The script \texttt{audit\_layouts.py} checks~\eqref{eq:basis} and the first differing degree for 184 signed directions on mixed alphabets. It also enumerates all \(19^2\) ordered pairs of irredundant layouts on three binary variables, including the empty release, at batch sizes one and two. For each of the four possible targets of size at least two, it forms both product laws by direct enumeration of the ordered data. Of the 1,444 comparisons, 292 give identical reports in distribution, exactly when \(I_n(U)=0\) for the corresponding witness. In 90 of those cases the union across batches covers \(U\). Finally it evaluates the latent construction in~\eqref{eq:parity} at \(\eta=\alpha=1/2\) for two through six children. These checks supplement the proofs.

\clearpage
\section{Fourier inversion and the critical regime}\label{app:fourier}

\subsection{A uniform bound on the central region}

This appendix first verifies the critical upper bound \(h^2=O(m^{2-\ell})\) for \(\ell\ge3\) directly on the two convolutions. Unlike the replacement proof, the calculation uses a joint exponential tilt. We then compute the limiting optimal testing error at the recovery threshold.

Use the transformed row coordinates of Section~\ref{sec:overlap}. The two finite-support integer laws, denoted \(P',Q'\), have a common mean \(\mu\), a common positive definite covariance \(\Sigma\) and agreement of all moments below order \(\ell\). Their supports contain \(0,e_1,\ldots,e_p\). Write \(p_m,q_m\) for their convolution masses. For complex \(w\) let \(M_P(w)=\EX_{P'}\exp(w^\top(Z-\mu))\), and define \(M_Q\) analogously, with \(Z\) in the transformed coordinates. Near zero, for real \(t\),
\[
 |M_P(w)-M_Q(w)|\le C\|w\|^\ell,\quad
 \log M_P(t)=\tfrac12 t^\top\Sigma t+O(\|t\|^3),
\]
and the same real expansion holds for \(Q'\).

For either law the modulus of \(M(t+iu)/M(t)\) on \([-\pi,\pi]^p\) is uniformly bounded by \(e^{-c\|u\|^2}\) near zero and by some \(\gamma<1\) away from zero, for all sufficiently small \(t\). The first bound follows from the uniform positive definiteness of the tilted covariance and the uniform Taylor remainder. For the second, equality of all phases on the support would require \(u\in2\pi\ZZ^p\). Compactness gives the uniform bound.

Put \(z=(x-m\mu)/\sqrt m\) and restrict first to \(\|z\|\le A\sqrt{\log m}\) for fixed \(A\). Let \(t=\Sigma^{-1}z/\sqrt m\). For either law,
\[
 e^{-t^\top(x-m\mu)} M(t)^m=
 \exp\{-z^\top\Sigma^{-1}z/2+O(\|z\|^3/\sqrt m)\},
\]
with a uniformly vanishing remainder. By Fourier inversion, \(p_m(x)-q_m(x)\) equals
\[
 \frac{e^{-t^\top(x-m\mu)}}{(2\pi)^p}
 \int_{[-\pi,\pi]^p}e^{-iu^\top(x-m\mu)}
       \big[M_P(t+iu)^m-M_Q(t+iu)^m\big]\,du .
\]
Use \(|a^m-b^m|\le m|a-b|\max(|a|,|b|)^{m-1}\). After extracting the preceding exponential factor the small-frequency integral is at most
\[
 Cm\int_{\RR^p}(\|t\|+\|u\|)^\ell e^{-c(m-1)\|u\|^2}\,du
 \le C' m^{-p/2}m^{1-\ell/2}(1+\|z\|^\ell).
\]
The remaining frequencies are exponentially small. With \(g_m(z)=m^{-p/2}e^{-z^\top\Sigma^{-1}z/2}\), this proves
\begin{equation}\label{eq:ft}
 |p_m(x)-q_m(x)|\le C g_m(z)m^{1-\ell/2}(1+\|z\|^\ell).
\end{equation}

For the denominator, under the same tilt of \(Q'\), the row mean is \(\mu+\Sigma t+O(\|t\|^2)\). The discrepancy between \(x\) and the tilted sum mean is \(O(\|z\|^2)=o(\sqrt m)\) uniformly. Invert the tilted characteristic function with \(u=v/\sqrt m\). After centering, the integrand converges uniformly on bounded \(v\)-sets to \(e^{-v^\top\Sigma v/2}\), is dominated on the expanding small-frequency region by \(e^{-c\|v\|^2}\), and has an exponentially small integral elsewhere. Thus the tilted mass at \(x\) is \(m^{-p/2}[(2\pi)^{-p/2}(\det\Sigma)^{-1/2}+o(1)]\) uniformly. Undoing the tilt gives \(q_m(x)\ge c' g_m(z)\).

Square~\eqref{eq:ft} and divide by this lower bound. The sum of \(g_m(z)(1+\|z\|^{2\ell})\) over the shifted mesh is uniformly bounded by Gaussian decay. This gives \(O(m^{2-\ell})\) on the central region. Outside it, bound the squared root difference by the sum of the two masses. Coordinatewise Hoeffding bounds make the tail \(O(m^{2-\ell})\) for sufficiently large fixed \(A\).

\clearpage
\subsection{The leading constant for a fixed pair}\label{app:critical}

Keep the laws, notation and layout of the previous subsection, with \(\ell\ge3\) and full coverage. Put \(\varepsilon_m=m^{1-\ell/2}\). For a multi-index \(\alpha\), set \(z^\alpha=\prod_j z_j^{\alpha_j}\), \(\alpha!=\prod_j\alpha_j!\). Write \(\phi_\Sigma\) for the centered normal density with covariance \(\Sigma\) and \(\Phi\) for the standard normal distribution function. Define
\begin{align}
 B(v)&=\sum_{|\alpha|=\ell}
      \big(\EX_{P'}(Z-\mu)^\alpha-\EX_{Q'}(Z-\mu)^\alpha\big)\frac{v^\alpha}{\alpha!},\notag\\
 G(z)&=\frac{B(-\partial_z)\phi_\Sigma(z)}{\phi_\Sigma(z)},\qquad
 V=\int_{\RR^p}G(z)^2\phi_\Sigma(z)\,dz .\label{eq:leading}
\end{align}
The operator replaces \(v_j\) by \(-\partial/\partial z_j\). The polynomial \(G\) has leading homogeneous part \(B(\Sigma^{-1}z)\), which is nonzero by the definition of \(\ell\). Thus \(0<V<\infty\).

\begin{theorem}[Critical testing limit]\label{th:critical}
For a fixed pair as above,
\begin{equation}\label{eq:leadingbd}
              m^{\ell-2}\bD(P^{[m]},Q^{[m]})\longrightarrow V/8.
\end{equation}
For independent batches with \(\min_b m_b\to\infty\) and \(T_\ell\to a\in[0,\infty]\), the optimal probability of error with equal priors tends to
\begin{equation}\label{eq:critical}
                     \Phi\big(-\sqrt{aV}/2\big).
\end{equation}
At \(a=\infty\) this denotes zero. The statement concerns testing two specified distributions.
\end{theorem}

\begin{proof}
With \(z=(x-m\mu)/\sqrt m\), Fourier inversion at tilt zero gives, uniformly on bounded \(z\)-sets,
\begin{align}
 m^{p/2}q_m(x)&=\phi_\Sigma(z)+o(1),\notag\\
 m^{p/2}\varepsilon_m^{-1}\big(p_m(x)-q_m(x)\big)&=G(z)\phi_\Sigma(z)+o(1).
 \label{eq:localprofile}
\end{align}
For the second assertion substitute \(u=v/\sqrt m\) in the integral. The difference \(M_P(iu)-M_Q(iu)\) is \(m^{-\ell/2}B(iv)+o(m^{-\ell/2})\) for fixed \(v\). In the difference of the \(m\)-th powers, divide the geometric sum of \(m\) products by \(m\). All products converge to \(e^{-v^\top\Sigma v/2}\) uniformly over the split of their \(m-1\) factors, by the common second-order expansion. The scaled integrand on the small-frequency region is dominated by \(C\|v\|^\ell e^{-c\|v\|^2}\), and the rest has exponentially small integral. Inverting \(B(iv)e^{-v^\top\Sigma v/2}\) gives~\eqref{eq:localprofile}. The phase has modulus one, so convergence of the integrals is uniform in \(z\).

Let \(A_m=\{\|z\|\le A\sqrt{\log m}\}\), with \(A\) large enough for both tail probabilities to be \(o(\varepsilon_m^2)\). Define \(R_m=(p_m/q_m-1)\id_{A_m}\) on the common support. Equation~\eqref{eq:ft} and the tilted lower bound give
\[
 |R_m|\le C\varepsilon_m(1+\|z\|^\ell)\id_{A_m},\qquad
 \|R_m\|_\infty=o(1).
\]
In particular \(\EX_{q_m}R_m=o(\varepsilon_m^2)\) by the tail bounds. On bounded sets,~\eqref{eq:localprofile} gives \(R_m/\varepsilon_m=G(z)+o(1)\). The polynomial bound and the uniform moment estimates of~\eqref{eq:weighted} give uniform integrability of the squares. The central limit theorem then gives \(\EX_{q_m}R_m^2/\varepsilon_m^2\to V\).

\clearpage
On \(A_m\), \((\sqrt{1+R_m}-1)^2=R_m^2(1/4+o(1))\) uniformly. Outside it the two tail masses bound the squared Hellinger contribution. Thus \(h^2\sim V\varepsilon_m^2/4\) and \(\bD\sim V\varepsilon_m^2/8\), proving~\eqref{eq:leadingbd}.

For \(0<a<\infty\), take one independent \(R_{m_b}\) for each batch under the product of the \(Q\) laws. The sum of their means is \(o(1)\) and the sum of their variances tends to \(aV\), since \(\sum_b\varepsilon_{m_b}^2=T_\ell\) and \(\min_b m_b\to\infty\). Their maximum absolute bound tends to zero. The Lindeberg condition holds, so their sum converges in law to \(N(0,aV)\). Also
\[
  \Var\left(\sum_b R_{m_b}^2\right)
     \le\max_b\|R_{m_b}\|_\infty^2\sum_b\EX R_{m_b}^2=o(1).
\]
Hence the sum of the squares converges in probability to \(aV\). With probability tending to one every batch falls in its central region, by the union bound. There the log likelihood ratio of the product laws satisfies
\[
       L_n=\sum_b\log(1+R_{m_b})
           =\sum_b R_{m_b}-\tfrac12\sum_b R_{m_b}^2+o_p(1).
\]
The remainder is bounded in absolute value by a constant times \(\max_b\|R_{m_b}\|_\infty\sum_b R_{m_b}^2\). Thus \(L_n\) converges in law under \(Q\) to \(N(-aV/2,aV)\). The optimal equal-prior error is \(\tfrac12\EX_Q\min(1,e^{L_n})\). The integrand is bounded and continuous. Splitting the limiting normal integral at zero and completing the square gives~\eqref{eq:critical}. The cases \(a=0,\infty\) follow directly from~\eqref{eq:testing} and~\eqref{eq:leadingbd}.
\end{proof}

\subsection{Evaluation for the path and the triangle}

For the three singleton counts in~\eqref{eq:path}, use the signs as coordinates in~\eqref{eq:leading}. This is an invertible affine change of the nonbaseline indicators. Under a linear change \(Z\mapsto LZ\), the new \(B\) is \(v\mapsto B(L^\top v)\). The chain rule and the normal density transformation give \(G_{\rm new}(Lz)=G(z)\), leaving \(V\) fixed. Translations cancel upon centering. The integer coordinates are still used in the inversion proof.

With \(P=P_{1/8}\), \(Q=P_0\), only the third mixed moment on all three signs differs. Thus \(B(v)=v_1v_2v_3/8\) and
\[
 \Sigma=\begin{pmatrix}1&1/2&1/4\\1/2&1&1/2\\1/4&1/2&1\end{pmatrix},
 \qquad
 M=\Sigma^{-1}=\tfrac13\begin{pmatrix}4&-2&0\\-2&5&-2\\0&-2&4\end{pmatrix}.
\]
For \(Z_0\sim N(0,\Sigma)\), put \(F(u,z)=\phi_\Sigma(z-u)/\phi_\Sigma(z)\). Gaussian integration gives \(\EX[F(u,Z_0)F(v,Z_0)]=\exp(u^\top Mv)\). Extract the coefficient of \(u_1u_2u_3v_1v_2v_3\) on both sides. The left gives \(64V\), and the right gives \(\sum_{\pi}\prod_{i=1}^3M_{i,\pi(i)}=112/27\), summing over the six permutations. Therefore
\[
         V=7/108,\qquad V/8=7/864,\qquad
         \Phi(-\sqrt V/2)=0.4493539\ldots .
\]
This is the limit for \(J=m\) in Table~\ref{tab:critical}.
\clearpage
\section{Explicit constants for the cumulant estimator}\label{app:constants}

This appendix makes Proposition~\ref{prop:explicit} numerical without any constants from the smoothing theorem. Use functions bounded by one and an even integer \(q\ge2\). Write \(\Pi_j\) for the partitions of \([j]\), \(\Pi'_j\) for those with at least two blocks and no singleton, and
\[
 K_j=\sum_{\pi\in\Pi_j}(|\pi|-1)!,\qquad
 \mathcal L_q(\pi)=
 \sum_{B\in\pi}D_{|B|,q|\pi|}
 \prod_{C\in\pi\setminus\{B\}}\left(K_{|C|}+D_{|C|,q|\pi|}\right).
\]
The following finite recursion uses smaller orders on the right when computing \(D_{j,q}\).
\begin{align*}
 D_{1,q}&=2\sqrt q,\\
 D_{j,q}&=2\sqrt q\,(2\sqrt{jq})^j+j(4\sqrt{jq})^j
           +\sum_{\pi\in\Pi'_j}\mathcal L_q(\pi) \qquad(j\ge2),\\
 A_{s,q}&=\sum_{\pi\in\Pi_s}\mathcal L_q(\pi).
\end{align*}
In the last line the one-block term uses the already computed \(D_{s,q}\).

\begin{proof}[Proof of the recursion]
For independent variables \(X_i\), symmetrize with independent copies \(X_i'\). Jensen bounds the \(L_q\) norm of \(\sum_i a_i(X_i-\EX X_i)\) by the norm of \(\sum_i a_i(X_i-X_i')\). Insert independent random signs. In the conditional even moment expansion, odd powers vanish and pairing bounds the moment by
\((q-1)!!\,(\sum_i a_i^2|X_i-X_i'|^2)^{q/2}\).
Minkowski in \(L_{q/2}\) thus gives the upper bound
\(2\sqrt q\,\|a\|_2\max_i\|X_i\|_{L_q}\).

For a singleton this proves the \(D_{1,q}/\sqrt{T_1}\) error bound and \(\|Y_{ba}\|_{L_q}\le2\sqrt q\).
The empirical centering error has norm at most \(2\sqrt q\sqrt{m_b/T_1}\).
Apply the preceding inequality to the independent products of \(j\) true centered counts, with coefficients \(w_{bj}/T_j\). H\"older bounds each product in \(L_q\) by \((2\sqrt{jq})^j\). To replace the means, telescope the \(j\) factors and use \(\|\wh Y_{ba}\|_{L_{jq}}\le4\sqrt{jq}\). Since \(\sum_b w_{bj}\sqrt{m_b/T_1}\le\sqrt{T_j}\), the two terms in \(D_{j,q}\) before the sum bound the resulting errors after multiplication by \(\sqrt{T_j}\).

The coefficient of a correction for \(\pi\in\Pi'_j\) is \(T_{j+1-|\pi|}/T_j\).
For \(B\in\pi\) of size \(r\), Cauchy--Schwarz and \(j\ge r+2(|\pi|-1)\) give
\[
 \frac{T_{j+1-|\pi|}}{T_j}
 \le\sqrt{\frac{T_{j+2-2|\pi|}}{T_j}}\le\sqrt{\frac{T_r}{T_j}}.
\]
True cumulants are bounded by \(K_j\), from the coefficients of the log moment generating function. Telescope the products, apply the inductive bound \(D_{r,q|\pi|}/\sqrt{T_r}\) to the changed block and use \(T_r\ge T_s\ge1\) elsewhere. H\"older gives \(\mathcal L_q(\pi)/\sqrt{T_j}\). The same telescoping in~\eqref{eq:moments}, now without correction coefficients, proves the bound \(A_{s,q}/\sqrt{T_s}\).
\end{proof}

\key{Numerical checks and reproduction.}
A separate replication package contains the data generators, integer checks from Appendix~\ref{app:four}, machine-readable tables, vector figures and build instructions. Run \texttt{python verify.py} in the extracted directory to check the archived results. Run \texttt{python reproduce.py --figures} to regenerate them in a fresh temporary directory. The latter checks all numerical outputs, replaces timing measurements by the archived values after verifying the configurations and compares the four figure files byte for byte.

The program \texttt{bounds.py} evaluates the recursion, checks the score bound numerically and compares all \(543^2\) ordered DAG pairs on four vertices. Of these, 41,501 satisfy the tested independence inclusion, and all satisfy the family inclusion in Section~\ref{sec:finite}. The programs \texttt{variance.py} and \texttt{gaps.py} check the redundant-split formula and the competing scores. Finite tests supplement the proofs.

\key{Use of generative AI.}
OpenAI Codex assisted with developing and checking mathematical arguments, implementing the numerical experiments, and drafting and revising the manuscript.
\clearpage
\section{Two extensions of the observation model}\label{sec:interfaces}

\subsection{Depth of a two-input computation}\label{sec:depth}

The scope of a released statistic differs from the number of inputs to a single gate. To make this distinction precise, allow a fixed, finite bank of deterministic Boolean circuits applied separately to each row. A leaf tests one coordinate against one category. It has depth zero. Each gate takes at most two Boolean inputs, with depth one plus the larger input depth. Each output increments its own counter by zero or one. There is no within-batch feedback or persistent state other than these sums. Only the terminal counts and the design are given to the estimator. The circuits are fixed across rows and batches. We allow unrestricted width and postprocessing.

\begin{corollary}[Depth threshold]\label{cor:depth}
An interface of depth at most \(h\) permits consistent recovery throughout \(\cP_k\) for some choice of circuits if and only if
\begin{equation}\label{eq:depth}
            T_{\lceil(k+1)/2^h\rceil}\ \longrightarrow\ \infty .
\end{equation}
In particular the least depth for a single release with increasing sample size is \(\lceil\log_2(k+1)\rceil\).
\end{corollary}
\begin{proof}
Each output depends on at most \(s=\min(2^h,d)\) coordinates by induction. Its count can be computed from the full table on any \(s\)-set containing those coordinates. Providing every such table can only increase information. Conversely, balanced AND trees applied to single-coordinate indicators realize every cell on every \(s\)-set at this depth. Apply Corollary~\ref{cor:single} for the coverage count and Theorem~\ref{th:main} for arbitrary batch sizes.
\end{proof}

\key{Width and storage.}
For a single release, suppose each reported object is a complete table on at most \(s\) coordinates, where \(k+1\le s\le d\). The minimum number of tables is the covering number \(C(d,s,k+1)\), the fewest \(s\)-sets containing every \((k+1)\)-set at least once. Smaller scopes can always be extended. Counting inclusions gives the lower bound
\(\lceil\binom d{k+1}/\binom s{k+1}\rceil\), which need not be tight. This counts tables, not bits. With \(R_S=\prod_{i\in S}|\cX_i|\), the direct cell representation uses \(\sum_S R_S\) counters, each of \(\lceil\log_2(m+1)\rceil\) bits for size \(m\). A separate AND tree for every cell takes \(\sum_S (|S|-1)R_S\) two-input gates, before sharing. A depth bound alone gives no small-width guarantee.

\key{Computational costs of the estimator.}
For a specified \(U\), the minimum cover can be found by a shortest path over subsets of \(U\), with arcs \(W\to W\cup(S\cap U)\) for \(S\in\cS\). Unit-cost subset operations give at most \(2^{|U|}|\cS|\) arc scans. For one target cell split into \(s\) pieces, after extracting the required counts, direct evaluation of~\eqref{eq:estimator} and~\eqref{eq:moments} takes
\[
 O\left(J\sum_{j=1}^s\binom sj j\,|\Pi([j])|\right)
\]
arithmetic operations. This counts explicit multiplication for each partition, without caching common terms. The number of target nonbaseline cells is
\(\sum_{1\le |U|\le k+1}\prod_{i\in U}(|\cX_i|-1)\).
Finally Algorithm 1 can scan at most \(\big[\sum_{j=0}^k\binom{d-1}{j}\big]^d\) parent assignments, checking acyclicity and adding cached scores. This is a statistical construction. Exact graph search and even the size of the output class can be large.

\clearpage
\subsection{Compatibility with a specified list of latent models}\label{sec:latent}

Here the output is a set of observationally compatible candidates. The estimator neither invents hidden variables nor selects the actual latent structure from equivalent explanations. A latent DAG can admit observationally indistinguishable explanations. A well-defined target is then the set of compatible structures relative to a specified list. We give a version of the threshold for this target. It shows where the fully observed calculation uses more than an indegree restriction.

Return to a common layout. Let \(\cG\) be finite, and let each \(G\in\cG\) specify a nonempty compact family of observable laws \(\cP_G\), for example the image of a compact set of finite latent mechanisms. Set
\[
 \cP=\bigcup_G\cP_G,\qquad
 \Gamma(P)=\{G:P\in\cP_G\},\qquad
 M_j(P)=(P_U:r(U)\le j).
\]
Assume all coordinates are covered, \(\Gamma\) is nonconstant on \(\cP\), and every law in \(\cP\) is strictly positive. Let \(j_*\) be the smallest positive integer such that, for all \(P,Q\in\cP\),
\begin{equation}\label{eq:fibers}
          M_{j_*}(P)=M_{j_*}(Q)\quad\Longrightarrow\quad
          \Gamma(P)=\Gamma(Q).
\end{equation}
It exists because \(M_{r(O)}\) contains the full law.

\begin{proposition}[Compatibility threshold]\label{prop:latent}
A single sequence of estimators recovers \(\Gamma(P)\) with probability tending to one for every \(P\in\cP\) if and only if \(T_{j_*}\to\infty\).
\end{proposition}
\begin{proof}
At \(j=j_*\), equation~\eqref{eq:fibers} gives
\(G\in\Gamma(P)\) exactly when \(M_j(P)\in M_j(\cP_G)\). Estimate \(M_j(P)\) to \(O_p(T_j^{-1/2})\) in maximum norm by Proposition~\ref{prop:moment}. Keep a structure when the distance of the estimate to its compact image is at most \(T_j^{-1/4}\). Incompatible images are at fixed positive distance from the truth. There are finitely many images, proving sufficiency. For \(j_*>1\), minimality supplies two laws with identical \(M_{j_*-1}\) and different compatibility sets. They must differ in \(M_{j_*}\), so their first distinguishing order is \(j_*\). For \(j_*=1\), any two laws with different answers have that order. Apply Theorem~\ref{th:distance}.
\end{proof}

\key{A single latent parent can require full coverage.}
Take independent fair signs \(P_0\) on \(d\) vertices. A second model has one latent root \(H\) with \(2^d\) states indexed by sign vectors \(h\). For \(0<\eta,\alpha<1\), let
\[
  \Pr(H=h)=2^{-d}(1+\eta\textstyle\prod_i h_i),\qquad
  \Pr(X_i=x_i\mid H=h)=(1+\alpha x_i h_i)/2 ,
\]
with conditionally independent children. All these probabilities are strictly positive. Expansion and summation over \(h\) give
\begin{equation}\label{eq:parity}
                   P_1(x)=2^{-d}(1+\eta\alpha^d\textstyle\prod_i x_i).
\end{equation}
Every proper marginal agrees with \(P_0\), but the independent graph is incompatible with \(P_1\). For any list satisfying the proposition that contains these laws and includes an independent model containing \(P_0\), one has \(j_*=r(O)\). Each visible vertex has at most one parent in the example. The state capacity of the root is essential to this construction. The example makes no claim about a binary hidden root, and recovery of a compatibility set need not identify a unique cause~\cite{evans}.

\key{Varying layouts.}
Call a family \(\cF\) of nonempty subsets identifying if equality of all marginals in \(\cF\) forces equality of \(\Gamma\) on \(\cP\). The exact condition becomes
\[
           \max_{\cF\ \mathrm{identifying}}\ \min_{U\in\cF} I_n(U)\longrightarrow\infty .
\]
For sufficiency use a maximizing family, the group estimator of Corollary~\ref{cor:vary} and the compact-image argument above. Only finitely many families occur. If the maximum stays below \(M\) on a subsequence, pass to a further subsequence on which \(\{U:I_n(U)>M\}\) is fixed. It cannot be identifying. Two laws agreeing on this family with different answers have bounded \(W\) in~\eqref{eq:energy}, so~\eqref{eq:totalerror} rules out consistency.

The proposition presumes access to the projected model sets. It establishes an information threshold without giving an efficient procedure to compute \(j_*\) or the distances. If supports change across candidate laws, the common-support argument used for necessity needs separate justification.
\clearpage
\section{The best competing equivalence class}\label{app:gaps}

A second DAG may be a different orientation of the same answer. Chen and Tian~\cite{chentian} give an algorithm for the \(k\) best equivalence classes. Here we only need the distance to the first different class. The following implementation uses two passes on the ordinary subset lattice. It also recovers a witnessing graph.

\key{Marking a local disagreement.}
Fix an exact minimizer \(G\) of the additive score \(F\) from Algorithm~2. Let \(N_i\) be its neighbors and \(C_i\) its unordered pairs of nonadjacent parents. In a transition from a prefix \(S\) to \(S+i\), vertex \(i\notin S\) chooses parents \(A\subseteq S\). Mark the transition unless both conditions hold,
\[
 A=S\cap N_i,\qquad
 \{\{u,v\}\subseteq A:u,v\text{ nonadjacent in }G\}=C_i.
\]
Every pair is settled at its later endpoint. The first test along a complete path therefore gives precisely skeleton equality. With that equality the second test at each vertex gives precisely collider equality. A path leaves the class of \(G\) if and only if it uses at least one mark.

\key{A shortest path through a mark.}
Write \(D(S)\) for the optimal prefix cost and \(R(S)\) for the minimum remaining cost, found by the reverse recursion on the same lattice. Neither restricts marks. Given \(S\), subsequent costs do not depend on how the prefix was assembled. Consequently the empirical class margin is
\[
 M=\min_{\text{marked }(S,i,A)}
 \{D(S)+c_i(A)+R(S+i)\}-F(G).
\]
Each term concatenates two compatible paths with a marked transition. Conversely any competing path has a mark, and its prefix and suffix cost at least the corresponding minima. Store the two cheapest \emph{distinct} parent sets in each subset-minimum table, merging and deduplicating two lists of length at most two at each update. At most one parent set, \(S\cap N_i\), can be unmarked. Precompute the collider test for candidate families. With word masks and fixed indegree, time and space remain \(O(d^2 2^d)\) and \(O(d2^d)\). Ties between classes give \(M=0\).

\key{A sensitivity certificate.}
Suppose the cost changes at vertex \(i\) range over an interval of length \(h_i\) across its parent sets. If \(M>\sum_i h_i\), a different class cannot win, since any score difference changes by at most that sum. For fixed prices and smallest fitted local cell \(\beta>0\), a contrast change of norm at most \(t\le\beta/2\) changes each local table by at most \(t\) in \(\ell_1\) by Parseval. Along the segment every cell is at least \(\beta/2\). Differentiating entropy and using zero total mass of the change gives \(h_i\le4t\log(2/\beta)\), counting both entropies and both signs. With \(B<\Delta\), the population minimizer is in the true class. Thus for any radius \(t\) covering the contrast error with probability \(1-\alpha\) or more, the probability of a wrong answer \emph{and} passing both \(t\le\beta/2\) and \(M>4dt\log(2/\beta)\) is at most \(\alpha\). This is an unconditional statement. The certificate can be empty, especially on the boundary.

\key{Diagnostic check.}
We drew 256 additional networks as in Section~\ref{sec:scaling} with \(d=4,k=2\) and 4,096 rows each. For direct reports, among networks with \(M>\gamma/2\) the exact class was correct in 107 of 178 cases, compared with 16 of 78 for smaller margins. For pair tables of size 32 with the conditional repair of Section~\ref{sec:wide} the counts were 31 of 116 and 10 of 140. Both use~\eqref{eq:mixed}. The half-price split is descriptive. Even a relatively large empirical margin can accompany a mistake. Enumeration checked both scores in all 512 fits and in 240 additional problems including ties.
\clearpage
\markboth{References}{References}
\phantomsection
\addcontentsline{toc}{section}{References}
\begingroup\linespread{1.035}
\endgroup
\end{document}